\documentclass[aps,prd,onecolumn,11pt,tightenlines,a4paper,superscriptaddress,preprintnumbers,floatfix,nofootinbib]{revtex4-2}
\usepackage{amsmath,amssymb}
\usepackage{tikz,physics,multirow}
\usepackage{tikz-feynman}
\tikzfeynmanset{compat=1.1.0}
\usetikzlibrary{shapes.misc}
\usetikzlibrary{arrows.meta, positioning}
\usepackage{makecell} 
\usepackage[utf8]{inputenc}
\usepackage[T1]{fontenc}
\usepackage{graphicx}
\usepackage{xcolor}
\usepackage[export]{adjustbox}
\usepackage[normalem]{ulem}
\usepackage{slashed}
\usepackage{braket}
\usepackage{booktabs}
\usepackage{hyperref} 
\hypersetup{colorlinks=true,linkcolor=blue,citecolor=blue,urlcolor=blue}

\newcommand{\eq}[1]{Eq.~\eqref{#1}}
\newcommand{\Figref}[1]{Fig.~\ref{#1}}
\newcommand{\Tabref}[1]{Tab.~\ref{#1}}
\newcommand{\Secref}[1]{Sec.~\ref{#1}}
\newcommand{\Appref}[1]{App.~\ref{#1}}
\newcommand{\be}{\begin{equation}}
\newcommand{\ee}{\end{equation}}
\def\bea{\begin{eqnarray} }
\def\eea{ \end{eqnarray} }
\newcommand{\GeV}{\,\text{GeV}}
\newcommand{\TeV}{\,\text{TeV}}

\newcommand{\DYM}{\text{D}} 
\newcommand{\half}{\frac{1}{2}}
\newcommand{\nn}{\nonumber}
\newcommand{\parent}[1]{\left(#1\right)}
\newcommand{\cD}{\mathcal{D}}
\newcommand{\cO}{\mathcal{O}}

\newcommand{\mnucl}{m_{\text{nucl}}}
\newcommand{\cf}{\text{cf}}
\newcommand{\vcf}{v_{\text{cf}}}

\definecolor{myblue}{RGB}{25,70,180}
\definecolor{grassgreen}{cmyk}{0.77,0,1,0.05}

\allowdisplaybreaks

\makeatletter
\renewcommand{\thesection}{\arabic{section}}
\renewcommand{\thesubsection}{\thesection.\arabic{subsection}}
\renewcommand{\thesubsubsection}{\thesubsection.\arabic{subsubsection}}
\def\p@subsection{}
\def\p@subsubsection{}
\newcommand{\jcaptocline}[6]{%
  \ifnum #1>\c@tocdepth\relax\else
    \addpenalty{\@secpenalty}%
    \vskip #6\relax
    \begingroup
      \parindent #2\relax
      \leftskip #2\relax
      \rightskip 2.4em plus 1fil\relax
      \parfillskip -2.4em\relax
      \interlinepenalty\@M
      \leavevmode
      \@tempdima #3\relax
      \advance\leftskip\@tempdima
      \null\nobreak\hskip-\leftskip
      #4\nobreak\hfill\nobreak
      \hbox to 2.4em{\hfil\textcolor{blue}{#5}}\par
    \endgroup
  \fi
}
\renewcommand*\l@section[2]{%
 \jcaptocline{1}{0em}{1.6em}{\bfseries #1}{#2}{0.22em}%
}
\renewcommand*\l@subsection[2]{%
 \jcaptocline{2}{1.7em}{1.85em}{#1}{#2}{0pt}%
}
\renewcommand*\l@subsubsection[2]{%
 \jcaptocline{3}{3.65em}{3.1em}{#1}{#2}{0pt}%
}
\renewcommand*\l@paragraph[2]{}
\renewcommand*\l@subparagraph[2]{}
\def\tocdepth@munge{}
\def\tocdepth@restore{}
\renewcommand{\tableofcontents}{%
  \begingroup
    \parskip=0pt\relax
    \baselineskip=14.1pt\relax
    \hypersetup{linkcolor=black}
    \par\noindent\rule{\linewidth}{0.45pt}\par
    \vspace{0.65em}%
    \noindent\textbf{Contents}\par
    \vspace{1.52em}%
    \let\appendix\@empty
    \@starttoc{toc}%
    \vspace{0.65em}\par\noindent\rule{\linewidth}{0.45pt}\par
  \endgroup
}
\makeatother

\begin{document}

\title{Phase Transitions and Gravitational Waves from\\ Breaking a Non-Abelian Dark Symmetry
\texorpdfstring{\\\hfill\normalfont\small\smash{\raisebox{2cm}{ }}}{ }
}

\author{Jörn Kersten}
\email{joern.kersten@uib.no}
\affiliation{Department of Physics and IPAP, Yonsei University, Seoul 03722, South Korea}
\affiliation{Department of Physics and Technology, University of Bergen, Postboks 7803, 5020 Bergen, Norway}
\affiliation{School of Physics, Korea Institute for Advanced Study, 85 Hoegi-ro, Seoul 02455, South Korea}

\author{Juhoon Son}
\email{juhoon.son@gssi.it}
\affiliation{Gran Sasso Science Institute (GSSI), Viale Francesco Crispi 7, 67100 L’Aquila, Italy}
\affiliation{INFN-Laboratori Nazionali del Gran Sasso (LNGS), Via G.~Acitelli 22, 67100 Assergi (AQ), Italy}

\author{Liliana Velasco-Sevilla}
\email{liliana.velascosevilla@gmail.com}
\affiliation{Department of Physics and IPAP, Yonsei University, Seoul 03722, South Korea}

\begin{abstract}
\noindent
Gravitational waves offer a unique probe of a dark sector with only weak
coupling to the Standard Model particles, if it includes spontaneous
symmetry breaking that proceeds via a first-order phase transition.
Using dimensional reduction, we construct the temperature-dependent
effective potential at the supersoft scale for models with $U(1)$ and
$SU(4)$ gauge symmetry.  We compute the parameters characterizing the
phase transition, finding a significant dependence on the choice of the
hard matching scale in the non-Abelian case.  We determine the resulting
stochastic gravitational wave background and discuss prospects for its
observation.  We focus on a scenario with $SU(4)$ symmetry where the
lightest dark baryon serves as dark matter candidate.
\end{abstract}

\maketitle
\clearpage
\tableofcontents
\thispagestyle{empty}

\section{Introduction}
\label{sec:intro}

The dark matter (DM) particle may be part of a more complicated dark sector
involving additional particles and interactions.  If this dark sector
includes a non-Abelian gauge symmetry, QCD-like dynamics lead to a rich
phenomenology.  For example, a stable dark hadron could be a DM
candidate~\cite{Hur:2007uz,Appelquist:2015yfa,Kribs:2016cew,Lonsdale:2017mzg},
and the confinement phase transition could lead to the production of
gravitational waves (GW)
\cite{Halverson:2020xpg,Bruno:2024wls,Agrawal:2025rhm,Houtz:2025mdd,Huber:2025wqd,Wang:2026wwp}
or trigger electroweak symmetry breaking \cite{Hur:2007uz}.
If the dark gauge symmetry is broken spontaneously by the vacuum
expectation value of an elementary scalar, the associated phase
transition can be of the first order, which would also lead to GW
production~\cite{Hindmarsh:2020hop}.  This option has been explored as
an explanation of the evidence for a stochastic GW background
reported~\cite{NANOGrav:2023gor,EPTA:2023fyk,Reardon:2023gzh,Xu:2023wog}
by Pulsar Timing Arrays~\cite{Banik:2024zwj,Zhou:2025zzz}
and as a way to obtain DM with TeV-scale masses and GW in the LISA
range~\cite{Croon:2018erz,Baldes:2018emh,Benincasa:2025tdr,Belyaev:2025llf}, for example.
In such scenarios, GW observations might become the key to probing the
properties of a dark sector that is difficult to access directly.

We study a scenario with a dark sector with $SU(N)$ gauge interactions
that also contains fermions.  Spontaneous symmetry breaking above the
electroweak scale leaves a non-Abelian subgroup unbroken, whose
confinement scale we choose around the GeV scale.  The lightest dark
baryon is then a DM candidate.  We assume a baryogenesis mechanism that
realizes the idea of asymmetric DM \cite{Kaplan:2009ag}, generating
similar asymmetries for both dark and Standard Model (SM) baryons.
In this way the scenario could address the observed ratio between DM and
baryons.

Taking this idea as a motivation for the region of interest in the
model's parameter space, we focus our attention on an accurate
computation of the parameters of the first-order phase transition (FOPT)
in the dark sector that govern the resulting GW spectrum.  We use the
well-studied Abelian Higgs model as a reference, which helps to validate
our calculations and to evaluate the changes brought about by the dark
sector's non-Abelian nature.  We specify our scenario and the
spontaneous breaking of its gauge symmetry in Secs.~\ref{sec:Model}
and~\ref{sec:SSB}.  We use dimensional reduction to determine the
finite-temperature effective potential in \Secref{sec:ThFT}, from which
we compute the nucleation parameters and the bubble wall velocity in
\Secref{sec:FOPTPar}.
The results and ensuing GW spectra are presented in \Secref{sec:Results}
and compared with those obtained for an Abelian dark sector.  We also
investigate the theoretical uncertainty arising from the choice of the
matching scale of dimensional reduction.

\section{Model setup} \label{sec:Model}
\subsection{Dark gauge symmetry and confinement}
We assume a dark sector that is weakly coupled to the
visible sector of SM particles via the Higgs portal.  The
dark sector particles are charged under an $SU(N)$ gauge group.  These
particles include a scalar $\phi$ that causes spontaneous symmetry breaking
to a non-Abelian subgroup $G \subset SU(N)$ and a FOPT leading to
GW~\cite{Croon:2018erz,Baldes:2018emh,Benincasa:2025tdr,Belyaev:2025llf}.  The
unbroken gauge theory with gauge group $G$ is asymptotically free and
has a confinement scale
\begin{equation} \label{eq:Lambdas}
\Lambda_\DYM \sim 5 \, \Lambda_\text{QCD} \sim 1\GeV \,,
\end{equation}
where $\Lambda_\text{QCD}$ is the QCD scale.

The dark sector also contains $N_f$ Dirac fermions $\psi_i$
(dark quarks, $i=1,\dots,N_f$) transforming under the fundamental representation of
$SU(N)$.%
\footnote{To simplify the initial discussion, we restrict ourselves to a
single fermion generation $\psi \equiv \psi_1$ for the time being.
In principle, we could consider chiral fermions but in that case we would have to worry about anomaly cancellation.}
In the unbroken $SU(N)$ theory, they have a mass term
\begin{equation}
	\mathcal{L}_f^\text{mass} = -m_V \, \overline\psi \psi \,.
\end{equation}
Below the symmetry breaking scale, the $SU(N)$ multiplet splits into
several multiplets of~$G$.  Upon confinement, the non-singlet multiplets 
form dark hadrons, whose masses depend on both $\Lambda_\DYM$ and $m_V$.
We assume the former contribution to dominate.  Consequently, dark
hadron masses are of $\mathcal{O}(\Lambda_\DYM)$ and thus roughly five
times as large as their SM counterparts.

In particular, the lightest baryon in the dark sector, $p_D$, has a mass
\begin{equation}
m_{p_D} \sim 5 \, m_p \,.
\end{equation}
This particle is stable due to the conservation of dark baryon number
and forms the DM\@.  Some baryogenesis mechanism%
\footnote{For the sake of generality, we do not restrict ourselves to a
specific mechanism, but an extension of leptogenesis \cite{Fukugita:1986hr}
where the singlet neutrinos also couple to dark leptons would be an
obvious choice.  See, e.g., \cite{Zurek:2013wia,Cirelli:2024ssz} for
reviews of suitable asymmetric DM scenarios.}
creates baryon and dark baryon asymmetries of similar size,
\begin{equation}
	\eta_D \sim \eta \,,
\end{equation}
where $\eta$ is the SM baryon-to-photon ratio and $\eta_D$
its dark baryon analogue,
\begin{equation}
	\eta_D = \frac{n_{p_D}-n_{\overline{p}_D}}{n_\gamma} \,.
\end{equation}
As usual, $n_X$ denotes the number density of particle $X$. With this
setup, we obtain the observed ratio between the densities of baryonic
matter and DM,
\begin{equation}
\label{eq:baryon-to-DM}
\frac{\Omega_b}{\Omega_\text{DM}} \sim \frac{m_p \eta}{m_{p_D} \eta_D} \sim \frac{\Lambda_\text{QCD}}{\Lambda_\DYM} \sim \frac{1}{5} \,,
\end{equation}
meaning that dark baryons compose the majority of DM.

\subsection{Cosmological history and dark sector}
Understanding the thermal history of the early Universe is essential for
constructing viable models of DM and baryogenesis as well as for our
dark sector models. The scenario described below traces the evolution of
a coupled dark and visible sector from the inflationary epoch through to
the present day. The key idea is that the dark sector, rather than being
completely decoupled from the SM, maintains a weak connection through a
Higgs portal interaction. This coupling allows for the establishment of
thermal equilibrium at a critical temperature, enabling the dark sector
to participate in baryogenesis while remaining largely invisible to
direct observation. As the Universe cools, a series of phase
transitions, confinement effects, and particle annihilations
progressively reduce the dark sector to its final stable state: DM that constitutes a significant portion of the Universe's energy density. The interplay between symmetry breaking, confinement dynamics, and decay processes determines which particles survive to the present day and how observable signatures might arise at collider experiments.

The cosmic inflation phase exponentially expands the Universe,
stretching quantum fluctuations to macroscopic scales and diluting any
pre-existing particle populations. At the end of inflation, the inflaton
field oscillates about its minimum and decays into SM and dark sector
particles, reheating the Universe to a temperature $T_{\text{RH}}$ that
is typically much higher than any energy scale relevant for the DM model under consideration. This reheating temperature sets the initial condition for all subsequent physics: it determines whether both sectors are populated, and establishes the initial abundance of particles that will later undergo baryogenesis. The magnitude of $T_{\text{RH}}$ is constrained by cosmological observations (particularly the tensor-to-scalar ratio from the cosmic microwave background) and by theoretical considerations regarding gravitino production in supersymmetric theories. In our scenario, we assume $T_{\text{RH}}$ is sufficiently high that both the dark and visible sectors are abundantly populated at the onset of thermal equilibration.

As the Universe expands and cools below $T_{\text{RH}}$, the dark and visible sectors begin to exchange energy and particles through the Higgs portal coupling
\begin{equation}
\mathcal{L}_\text{portal} =
\lambda_\text{portal} H^\dagger H \, \phi^\dagger \phi \,,
\end{equation}
where $H$ is the SM Higgs doublet.
The key process enabling equilibration is the reaction $HH \leftrightarrow \phi\phi$. At high temperatures, the cross section for this process scales as $\sigma \sim T^{-2}$, leading to a reaction rate
\begin{equation}
\Gamma \sim \sigma n \sim T^{-2} T^3 = T \,,
\end{equation}
where $n \sim T^3$ is the number density of particles. Comparing this to the Hubble expansion rate $H \sim T^2 / M_{\text{Pl}}$ (where $M_{\text{Pl}}$ is the Planck mass), we find
\begin{equation}
\frac{\Gamma}{H} \sim T^{-1} \,.
\end{equation}
This means that at sufficiently high temperatures, the reaction rate becomes slower than the expansion rate, preventing thermal equilibrium from being established at arbitrarily early times. Only when the temperature drops to a critical value $T_{\text{eq}}$ does the reaction rate exceed the Hubble rate, allowing the two sectors to reach a common temperature. This temperature defines the onset of thermal equilibrium between the dark and visible sectors, a crucial precondition for subsequent baryogenesis to leave comparable asymmetries in both sectors. In the following we explain our vision of this scenario in the context of the thermal history of the universe.

Baryogenesis is the process by which a net asymmetry between baryons and
antibaryons is generated: it must occur within a thermal history consistent with the evolution described above. In this scenario, because the dark and visible sectors are in thermal equilibrium at the temperature when baryogenesis takes place, any CP-violating process that generates a baryon asymmetry in the SM sector automatically generates a corresponding dark baryon asymmetry of similar magnitude. This parallel generation of asymmetries is a key feature of the model: it ensures that both sectors contain matter-antimatter imbalances, which subsequently determine their final relic abundances after all annihilation and decay processes have concluded. The specific mechanism of baryogenesis (whether through electroweak baryogenesis, leptogenesis, or another process) is not central to the scenario, but the timing and efficiency of asymmetry generation directly affect the abundances of dark baryons relative to dark mesons and glueballs at later stages of evolution.

At a temperature $T_N$ (the nucleation temperature), the dark $SU(N)$ gauge group undergoes spontaneous symmetry breaking to a subgroup $G$, triggered by a vacuum expectation value $v_D$ acquired by a dark sector scalar field. This breaking is typically achieved through a first-order phase transition, meaning that bubbles of the broken phase nucleate and expand throughout the plasma, eventually percolating to complete the transition. The energy released during this phase transition can generate gravitational waves, providing an observable signature that is complementary to particle physics searches. For perturbative calculations to remain reliable, we require
\begin{equation}
v_D \gg \Lambda_\DYM \,,
\end{equation}
where $\Lambda_\DYM$ is the dynamical scale of the dark gauge group (the scale at which the dark force becomes strong and confinement occurs). From a phenomenological perspective, we prefer the symmetry-breaking scale to lie in the range
\begin{equation}
100\,\text{GeV} \lesssim v_D \lesssim 1\,\text{PeV} \,,
\end{equation}
as this range provides both theoretical consistency and interesting experimental signatures at collider experiments. The pattern of symmetry breaking (which generator of $SU(N)$ is preserved in the subgroup $G$) determines which dark particles exist below the breaking scale and how they interact.

As the Universe continues to cool toward the scale $\Lambda_\DYM$, the unbroken dark gauge group (the subgroup $G$ that survives the symmetry breaking) becomes strongly coupled. Confinement sets in, and the free dark quarks and gluons are bound into color-singlet states: dark baryons (composed of dark quarks, analogous to protons and neutrons in the SM),
dark mesons (quark-antiquark bound states), and dark glueballs (bound
states of gluons only). The lightest dark baryon---analogous to the
proton in SM hadrons---is stable or extremely long-lived and serves as
the DM candidate. At this stage, the abundance of the symmetric
component (equal numbers of baryons and antibaryons) undergoes efficient
annihilation, with baryon-antibaryon pairs annihilating into lighter
dark hadrons such as dark pions. This annihilation reduces the total
dark hadron abundance but leaves the asymmetric component---dark baryons
from the baryon asymmetry generated earlier---largely unaffected. The
result is that the DM abundance is determined primarily by the baryon
asymmetry, rather than by a thermal freeze-out process as in
conventional DM scenarios.

Dark mesons and glueballs, being color-singlet combinations of dark
quarks and gluons without baryon number, are not protected by any global
symmetry in the dark sector (or in the coupled dark-visible system).
Consequently, they can decay back into SM particles via the Higgs portal
interaction that couples the dark sector to the Higgs field. These
decays proceed as follows: dark mesons and glueballs convert into dark
fermions, scalars, or as in the case presented in our work dark gauge
bosons, which then couple to the portal and annihilate or decay into SM
particles (Higgs bosons, top quarks, electroweak gauge bosons, etc.).
Crucially, these decay processes occur rapidly because there is no
symmetry preventing them and the coupling strength is set by the portal
coupling strength $\lambda_{\text{portal}}$. The net effect is that the
dark meson and glueball abundances are efficiently depleted, leaving the
DM (the lightest dark baryon, protected by baryon number conservation) as the sole significant component of the dark sector in the present-day Universe.

Observational constraints on this DM model arise from multiple
avenues at collider experiments and beyond. At the Large Hadron Collider
(LHC), the production mechanism for dark sector particles is
via Higgs portal interactions: the Higgs boson decays to dark fermions
or scalars, which subsequently hadronize into dark mesons, glueballs, or
baryons. This manifests in searches for monojet events (a single jet
recoiling against missing energy from escaping dark particles) and
monophoton events (a single photon recoiling against missing energy),
when the dark particles escape the detector unobserved. Additionally,
precision measurements of the Higgs decay width constrain the branching
ratio for invisible decays into dark sector particles \cite{ATLAS:2023tkt}.
These constraints become relevant when the coupling
$\lambda_\text{portal}$ is of order $10^{-2}$ and
when dark particles are sufficiently light to be kinematically accessible.
The proposed electron-positron Future Circular Collider (FCC-ee) offers
improved sensitivity through direct production channels such as
$e^+ e^- \to Z H \to \text{SM particles and dark quarks}$,
enabling precision measurements of dark sector properties over a wide
range of parameter space \cite{Cazzaniga:2025piw}.
Taken together, these experimental constraints significantly restrict
the viable parameter space of models incorporating the thermal history
outlined above, with particularly strong bounds on the portal coupling
for DM masses below the Higgs mass and on the nucleation temperature and symmetry-breaking scale for cases where dark particles are produced on shell.

\section{Spontaneous breaking of the dark $SU(N)$ gauge symmetry}
\label{sec:SSB}
\subsection{Breaking with a fundamental scalar}

The Lagrangian of a gauge theory involving a scalar field $\Phi$ in a
non-trivial representation of $SU(N)$ is given by
\begin{equation}
\mathcal{L} = -\frac{1}{4} F_{\mu\nu}^a F^{a\mu\nu} + (D_\mu \Phi)^\dagger (D^\mu \Phi) - V(\Phi)
\,,
\end{equation}
where $F_{\mu\nu}^a$ is the field strength tensor of the gauge field
$A_\mu^a$ ($a=1,\dots,N^2-1$),
$D_\mu=\partial_\mu-ig A_\mu^a T^a$ the covariant derivative
(with $g$ denoting the gauge coupling and $T^a$ the $SU(N)$ generators),
and $V(\Phi)$ the scalar potential.
For a scalar field in the fundamental representation of $SU(N)$,
whose components we denote by $\Phi^i$ ($i=1,\dots,N$),
the most general renormalizable potential is
\begin{equation} \label{eq:ScalarPotential}
V(\Phi)=m^2\Phi^\dagger\Phi+\lambda(\Phi^\dagger\Phi)^2 \,.
\end{equation}
For $m^2<0$, the minimum occurs at $\braket{\Phi}^i = \frac{v_D}{\sqrt{2}}\delta^i_N$, up to global
$SU(N)$ rotations, with $v_D = |m|/\sqrt{\lambda}$. The unbroken
subgroup $G$ is the stabilizer of $\braket{\Phi}$, i.e., those $U \in
SU(N)$ such that $U \braket{\Phi} = \braket{\Phi}$.
This condition implies $G \cong SU(N-1)$. Thus, the breaking pattern is
\begin{equation} \label{eq:FundPattern}
SU(N) \rightarrow SU(N-1)
\end{equation}
for $N>2$.%
\footnote{For $N=2$ with $\braket{\Phi} = (v_D,0)^T$, we have a
special case where the gauge group is broken completely, $SU(2) \to 1$,
which is not of interest here.}
The broken generators correspond to the coset $SU(N)/SU(N-1) \simeq S^{2N-1}$,
leading to $2N-1$ would-be Nambu-Goldstone bosons.  The gauge bosons
associated with these broken generators acquire mass of order $v_D$ via
the Brout-Englert-Higgs mechanism.

The fundamental fermion multiplet of $SU(N)$ splits into a fundamental
multiplet and a singlet of $SU(N-1)$.  The $SU(N-1)$ fundamental multiplet
confines into dark hadrons at the scale $\Lambda_\DYM$.  In particular, the
dark baryons contain $N-1$ dark fermions.
The singlet fermion is assumed to obtain a mass significantly above
$\Lambda_\DYM$ so that it decays to dark hadrons.  One option for
generating this singlet mass is embedding the scenario in a spacetime
with additional dimensions and employing a brane-localized mass term
\cite{SCPpersonal}.

\subsection{Beta functions} \label{sec:betaFunctions}

For a compact simple gauge group $G$, the one-loop $\beta$ function for the gauge coupling is given by \cite{Gross:1973ju, Politzer:1973fx}
\begin{equation} \label{eq:betag}
\frac{dg}{d\ln\mu} = \beta_0 g^3 \,,
\end{equation}
where $\mu$ is the renormalization scale and
\begin{equation} \label{eq:beta0}
\beta_0 = -\frac{1}{16\pi^2}\left[
\frac{11}{3} C_2(G) - \frac{1}{3} N_s \, S_2(R_s) - \frac{4}{3} N_f \, S_2(R_f)
\right] ,
\end{equation}
assuming that all non-singlet scalars and fermions transform under the
representation $R_s$ and $R_f$, respectively, of the gauge group.
Here, $N_s$ and $N_f$ denote the number of complex scalars and Dirac fermions, respectively, while $C_2(R)$ and $S_2(R)$ are the quadratic Casimir and Dynkin index of the representation $R$, respectively. For $G=SU(N)$,
\begin{equation}
C_2(G)=N=S_2(G),\quad C_2(F)=\frac{N^2-1}{2N},\quad S_2(F)=\half \,,
\end{equation}
whereas for $G=U(1)$,
\begin{equation}
C_2(G)=0,\quad C_2(R)=S_2(R)=q^2,
\end{equation}
where $q$ is the $U(1)$ charge associated with the representation $R$.

The renormalization group (RG) equation \eqref{eq:betag} has the solution
\begin{equation} \label{eq:SolRGE}
\frac{1}{g^2(\mu)}=\frac{1}{g^2(\mu_0)}+\beta_0 \,\ln\parent{\frac{\mu_0^2}{\mu^2}} .
\end{equation}
For an asymptotically free theory, $\beta_0<0$, and thus the solution has a pole at low energy, which we can use to define the characteristic
scale $\Lambda_\DYM$ of the theory,
\begin{equation} \label{eq:DefLambda}
g(\mu) \xrightarrow{\mu \to \Lambda_\DYM} \infty \,.
\end{equation}
Of course, the one-loop $\beta$ function does not accurately describe
the running close to the pole.  However, as our setup relies only on the
order of magnitude of $\Lambda_\DYM$, see \eq{eq:Lambdas}, and as the
value of the gauge coupling at higher energies depends only logarithmically
on $\Lambda_\DYM$, \eq{eq:DefLambda} provides a sufficiently accurate
approximation of the confinement scale for our purposes.

We use \eq{eq:DefLambda} as the boundary condition for the running of the gauge coupling.  Then, \eq{eq:SolRGE} with $\mu_0=\Lambda_\DYM$
and $\mu=v_D$ allows us to express
the gauge coupling at the symmetry-breaking scale, where we
are interested in the conditions for a FOPT producing observable GW,
\begin{equation} \label{eq:g2vD}
	g^2(v_D) = \frac{1}{-\beta_0 \, \ln\frac{v_D^2}{\Lambda_\DYM^2}} \,.
\end{equation}

For the breaking pattern \eqref{eq:FundPattern} with a fundamental scalar,
the gauge theory below $v_D$ has a $SU(N-1)$ gauge symmetry.  It contains
a single physical scalar that is a gauge singlet and thus does not
contribute to the $\beta$ function. In addition, there are $N_f$ Dirac
fermions in the fundamental representation and $N_f$ singlet fermions.
Consequently, \eq{eq:beta0} becomes
\begin{equation}
	\beta_0 = 
	-\frac{1}{48\pi^2} \left[ 11\,(N-1) - 2\,N_f \right].
\end{equation}
The values of $g^2(v_D)$ resulting from \eq{eq:g2vD} in this setup are
tabulated in \Tabref{tab:gAtv4} for $N=4$ and different choices of $v_D$
and $N_f$.
Note that $N_f$ should be sufficiently small to allow confinement, $N_f<11(N-1)/2$.

\begin{table}
\centering
\begin{tabular}{cccccc}
\toprule
$N_f$ & \multicolumn{5}{c}{$v_D$} \\
& $10^2\GeV$ & $10^3\GeV$ & $10^4\GeV$ & $10^5\GeV$ & $10^6\GeV$ \\
\midrule
1 & 1.29 & 1.05 & 0.911 & 0.815 & 0.744 \\
2 & 1.33 & 1.09 & 0.942 & 0.842 & 0.769 \\
3 & 1.38 & 1.13 & 0.976 & 0.873 & 0.797 \\
4 & 1.43 & 1.17 & 1.01 & 0.907 & 0.828 \\
5 & 1.50 & 1.22 & 1.06 & 0.946 & 0.863 \\
6 & 1.57 & 1.28 & 1.11 & 0.990 & 0.904 \\
\bottomrule
\end{tabular}
\caption{Values of the gauge coupling at the symmetry-breaking scale $v_D$,
determined by \eq{eq:g2vD} for $\Lambda_\DYM=1\GeV$ and $N=4$.  Note that in this case we
calculate the running from $\Lambda_\DYM$ to $v_D$ in an $SU(3)$ gauge
theory as $N-1=3$.}
\label{tab:gAtv4}
\end{table}

\section{Thermal field theory and dimensional reduction} \label{sec:ThFT}

Finite-temperature quantum field theory provides the framework for
describing quantum systems in thermal equilibrium
\cite{Quiros:1999jp,Laine:2016hma}. In this formalism, the temporal
direction is analytically continued to imaginary Euclidean time and
compactified on a circle of circumference $\beta = 1/T$. As a
consequence, fields decompose into discrete Matsubara modes with
effective masses squared $m^2+(2\pi n T)^2$, where $m$ is the mass at
zero temperature and $n$ is an integer.  These hierarchical thermal
masses naturally motivate an effective field theory (EFT) description at
high temperature \cite{Farakos:1994kx, Braaten:1995cm, Kajantie:1995dw}. This observation forms the basis of dimensional
reduction, where heavy nonzero Matsubara modes are integrated out to
construct an infrared-safe three-dimensional effective theory.

\subsection{Dimensional reduction}
We consider an $SU(N)$ gauge theory containing a fundamental scalar $\Phi$ and fermionic fields $\psi$, for which no renormalizable Yukawa term is permitted for $N\geq 4$. The Euclidean Lagrangian is given by
\be
L_E=\frac{1}{4}F_{\mu\nu}F_{\mu\nu}+(D_\mu\Phi)^\dagger (D_\mu\Phi)+V(\Phi)+L_\psi+\delta L,
\ee
where the group indices have been suppressed. The term $L_\psi$ represents the Lagrangian for the fermionic fields, while $\delta L$ includes the counterterms. The scalar potential is given by
\eq{eq:ScalarPotential}.

At high temperatures, the standard perturbative expansion in powers of $g$ suffers from IR divergences, which is the so-called the Linde problem \cite{Linde:1980ts}. This arises because the IR bosonic modes are highly occupied at high temperatures, shifting the effective loop expansion parameter for modes with $E\ll T$ according to
\be
g^2\to g^2 n_B(E,T)=\frac{g^2}{e^{E/T}-1}\approx\frac{g^2 T}{E},
\ee
where $n_B$ is the Bose-Einstein distribution function. The traditional
recipe to mitigate the IR problem is the so-called daisy resummation
\cite{Parwani:1991gq,Arnold:1992rz}. Although these methods are useful
at high temperatures, they can still suffer from issues such as under-
or overcounting diagrams depending on the choice of scheme, as well as RG scale dependences.

As an alternative approach, one can use a hierarchy between 
zero modes ($n=0$) and non-zero modes ($n\neq 0$) at high temperatures ($2\pi T\gg |m|$). Assuming the standard power-counting relation $g^2\sim\lambda$, one can construct a 3d EFT for the static IR modes by integrating out the UV modes. This EFT reproduces the correlation functions of the full theory at large distances, $R\gg 1/T$. The Wilson coefficients of the EFT are determined by matching correlation functions in the full and effective theories at the appropriate matching scale. 

\begin{figure}[t]
\centering
\includegraphics[width=.96\linewidth,trim=100 248.67 0 140,clip]{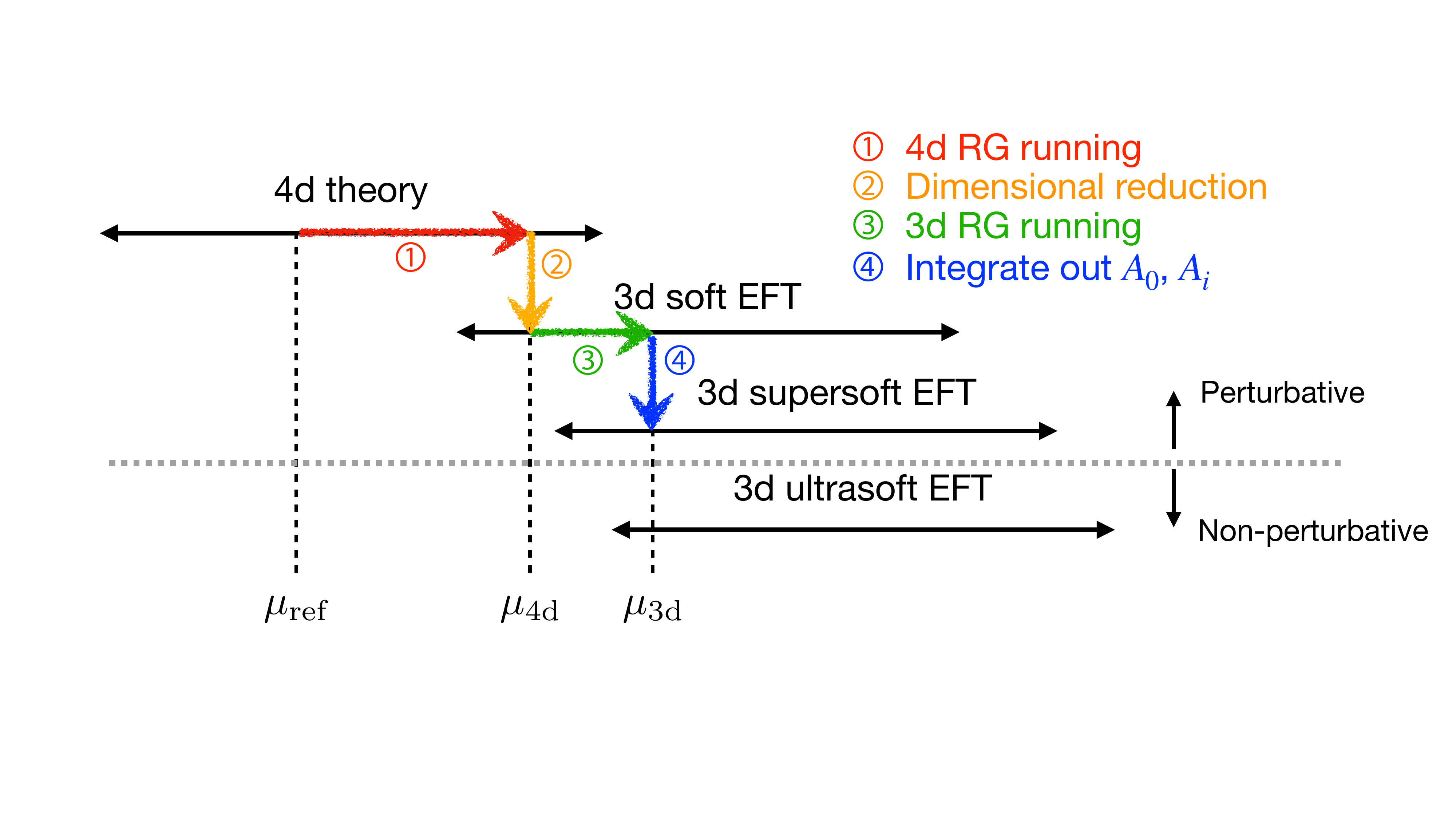}
\par\smallskip
{\small
\begin{tabular}{ccc}
\toprule
Scale & Terminology & Physical degrees of freedom\\\midrule
$\pi T$ & Hard (=Superheavy) & Bosonic non-zero modes $\varphi_{n\neq 0}$, all fermionic modes $\psi_n$\\
$gT$ & Soft (=Heavy) & Debye-screened temporal boson $A_0$, vector boson $A_i$\\
$g^{3/2}T/\sqrt\pi$ & Supersoft & Scalar $\phi$ that nucleates\\
$g^2 T/\pi$ & Ultrasoft (=Light) & Scalars with $m_i^2\approx-\gamma_i T^2$, bosons that are not Higgsed\\
\bottomrule
\end{tabular}}
\caption{Dimensional-reduction workflow and scale hierarchy. The energy scale decreases from left to right, with horizontal arrows indicating the validity range of each EFT. The accompanying table details the scale hierarchy, standard terminology for each scale, and associated physical degrees of freedom.}
\label{fig:SketchDR}
\end{figure}

After integrating out the UV modes, scalars acquire the one-loop thermal masses
\be
m_{\text{eff}}^2(T)=\gamma T^2+m^2,\quad\gamma\sim\#g^2+\#g^4+\dots,
\ee
where $\gamma$ includes all loop corrections from hard modes.  In
\Figref{fig:SketchDR}, we present a sketch of the involved scales in the dimensional reduction framework.
Each scale listed in the table represents the characteristic energy scale of the corresponding EFT, whereas the scales in the diagram denote the reference scale $\mu_{\text{ref}}$, at which the input parameters are defined, and the matching scales at which successive EFTs are matched. The first scale, $\mu_{\text{4d}}$, corresponds to the hard matching scale and is typically set to $\pi T$. In our analysis, we vary $\mu_{\text{4d}}$ around this value to check for the scale-dependence of the
results. The second scale, $\mu_{\text{3d}}$, is the soft matching scale
where the 3d EFTs are matched. Theories above the dashed line remain
within the perturbative regime. In contrast, the ultrasoft EFT below the
dashed line is non-perturbative and should be treated with lattice
techniques. The dimensional reduction is performed using the Wolfram package \texttt{DRalgo} \cite{Schicho:2021cpc}.

In the soft theory, the mass squared parameter of the background scalar
field obtains a thermal correction
\be
m_3^2\approx m^2+\lambda T^2\sim m^2+(gT)^2
\ee
at leading order. Phase transitions often occur below the Debye mass
scale, where the one-loop correction cancels the tree-level part. Then
the temporal scalars can also be integrated out, yielding an ultrasoft
theory with
\be
\bar{m}_3\sim g^2 T \,.
\ee
In the broken phase, vector modes acquire masses via the Brout-Englert-Higgs mechanism. 
The mass of the nucleating field $\phi$ is given by
\be
\label{eq:mnucl}
\mnucl^2\equiv\frac{d^2}{d\phi_3^2}V^{\text{supersoft}}_{\text{eff,LO}}=m_3^2+3\lambda_3 \phi_3^2+\Pi\sim\parent{\frac{g^{3/2}}{\sqrt{\pi}}T}^2,
\ee
where $\Pi$ is the resummed contribution from the soft gauge fields. This scale is known as the \emph{supersoft} scale \cite{Gould:2023ovu}, at which the NLO contributions to the effective potential become comparable to the tree-level terms, thereby generating the barrier required for a first-order transition.

The nucleation scale $\Lambda_n$ is the inverse bubble radius, determined by 
the effective mass $\mnucl(\phi_3)$ of the nucleating field \cite{Gould:2021ccf}. The bounce action 
computation relies on a derivative expansion, which assumes that the bounce $\phi_{CB}$ varies slowly compared to the mass (for reviews and related references, see \cite{Ekstedt:2021kyx}). The LO and NLO contributions scale as
\be
S^{\text{LO}}_{\text{nucl}}\sim g^{-3/2},\quad S^{\text{NLO}}_{\text{nucl}}\sim g^{-1/2},
\ee
yielding the nucleation rate
\be
\Gamma=A\exp\parent{\frac{a}{g^{3/2}}+\frac{b}{g^{1/2}}}(1+\cO(\sqrt{g}))
\,.
\ee
The prefactor $A$ (with dimension $T^4$) must be computed using the
fluctuation determinant, but its effects are NLO exponent terms, i.e.,
of higher order \cite{Hirvonen:2021zej}.

The full equation of motion for the critical bubble is
\be
Z_3(\phi)\partial_r^2\phi+\frac{2}{r}Z_3(\phi)\partial_r\phi+\half Z_3'(\phi)(\partial_r\phi)^2=V_{\text{eff}}'(\phi).
\ee
For the NLO action, the LO piece of the critical bubble, obtained using the LO effective potential, should be sufficient.
At the bubble tail, the scale hierarchy breaks down; we currently neglect this and compute only the LO action.\footnote{Once the LO critical bubble is obtained, we can determine the masses of the relevant degrees of
freedom as functions of radius $r$ from the center of the bubble.
However, at the bubble tail $r>r_t$, vector boson masses become smaller
than the nucleating field. This means that the condition
$x=\lambda_3/g_3^2\ll 1$ is no longer valid, and neither is the
derivative expansion. This is known as the shifting-scale hierarchy
\cite{Gould:2021ccf,Kierkla:2025qyz}. The resolution of this issue is
discussed in Ref.~\cite{Gould:2021ccf}, but it goes beyond the scope of our work.}

In summary, we use the following procedure to arrive at the predicted GW
spectrum.
\begin{enumerate}
\item Set the input parameters $\{g^2,m^2,\lambda\}$ at the reference scale
 $\mu_\text{ref} \equiv \mu_0$.
\item 4d RG running to hard matching scale $\mu_\text{hard}=\pi T$. Different choices are
 possible and can be considered to estimate theoretical uncertainties.  
\item Dimensional reduction to the 3d soft EFT at the hard matching scale.
\item Integrate out gauge bosons to obtain the supersoft EFT\@. We integrate out the temporal and spatial modes (soft $\to$ supersoft), and compute the LO effective potential, $V_\text{eff,3d}$ at the
 nucleation scale $\Lambda_n\equiv\mu_\text{supersoft}$ which is defined as
 \be
 \label{eq:supersoftScale}\mu_\text{supersoft}=g^{3/2}T/\sqrt{\pi}.
 \ee
 The soft couplings are computed up to NLO, with the choice $\mu_{\text{3d}}=\mu_{\text{supersoft}}$. Different choices may be possible, for example, $\mu_{\text{3d}}=m_D$.
\item Obtain LO bounce action using \texttt{CosmoTransitions} \cite{Wainwright:2011kj}, then nucleation rate $\Gamma=T^4e^{-S_{\text{nucl}}^{\text{LO}}}$ 
 (see \Secref{sec:NuclRate}).
\item Obtain the PT parameters and thermodynamic quantities
 (see Secs.~\ref{sec:NuclPars} and~\ref{sec:WallVelocity}).
\item Compute the GW spectrum $\Omega_\text{GW}(f)$
 (see \Secref{sec:GWDensity}).
\end{enumerate}

\subsection{Abelian Higgs model}
As a first application of the formalism introduced in the previous
section, we consider the Abelian Higgs model with $U(1)$ gauge symmetry
in a dark sector and the 4d Lagrangian
in Euclidean space
\be
L^{\text{E}}_{\text{4d}}=L^{\text{E}}_{\text{Kin.}}+V(\phi)=\frac{1}{4}F_{\mu\nu}F_{\mu\nu}+(D_\mu\Phi)^*(D_\mu\Phi)+m^2\Phi^*\Phi+\lambda(\Phi^*\Phi)^2
\,,
\ee
where $D_\mu\Phi=(\partial_\mu-igA_\mu)\Phi$. 
For recent studies of the effective potential of this model with
dimensional reduction techniques, see, e.g.,
\cite{Ekstedt:2024etx,Christiansen:2025xhv,Feng:2026iqo}.
After the dimensional reduction at the hard matching scale $\mu_{\text{4d}}$, we obtain the 3d EFT Lagrangian
\bea
L_{\text{3d}}&=&\frac{1}{4}F_{ij}F_{ij}+(D_i\Phi_3)^*(D_i\Phi_3)+m_3^2\Phi_3^*\Phi_3+\lambda_3(\Phi_3^*\Phi_3)^2+L_{\text{temporal}},\nn\\
L_{\text{temporal}}&=&\half(\partial_i A_0)^2+\half m_D^2 A_0^2+\frac{1}{4!}\lambda_A A_0^4+\half\kappa A_0^2\Phi_3^*\Phi_3,
\eea
from which the tree-level effective potential at the soft scale ($\sim gT$) is identified in terms of the real background field $\phi_3$,
\be
V^{\text{soft}}_{\text{eff,LO}}=\half m_3^2\phi_3^2+\frac{1}{4}\lambda_3\phi_3^4.
\ee
During the phase transition, the spatial gauge modes acquire a mass. By further integrating out these massive gauge modes, together with the Debye-screened temporal scalar, we obtain the supersoft effective potential
\be
V^{\text{supersoft}}_{\text{eff,LO}}=\half m_{3}^2\phi_3^2+\frac{1}{4}\lambda_{3}\phi_3^4-\frac{1}{6\pi}M_{V}^3-\frac{1}{12\pi}M_{T}^3,
\ee
where $M_V$ and $M_T$ denote the field-dependent masses of the vector boson and temporal scalar, respectively, in the broken phase. They are given by
\be
M_V^2=g_{3}^2\phi_3^2,\quad M_T^2=m_{D}^2+\half\kappa\phi_3^2.
\ee
The 3d EFT parameters, expanded up to NLO, are given by
\begin{align}
g_3^2 &= g^2 T - \frac{g^4 T L_b}{48\pi^2}, \\[6pt]
\lambda_3 &= \lambda T + \frac{T}{16\pi^2} \Bigl[
  g^4(2 - 3L_b)
  + 6g^2 L_b \lambda
  - 10L_b\lambda^2
\Bigr], \\[6pt]
m_3^2 &= m^2 + \frac{T^2}{12}(3g^2 + 4\lambda) \nn\\
&\quad + \frac{1}{576\pi^2} \Biggl\{
12g^2 \Bigl[
  9L_b m^2
  + 2T^2 \lambda(1 + 6\gamma_E - 3L_b - 72\ln A)
\Bigr] \nn\\
&\qquad + 24\lambda \Bigl[
  L_b(\lambda T^2 - 6m^2)
  - 6\lambda T^2(\gamma_E - 12\ln A)
\Bigr] \nn\\
&\qquad - g^4 T^2 (8 + 108\gamma_E - 69L_b - 1296\ln A) \nn\\
&\qquad + \frac{1}{32\pi^4}\ln\parent{\frac{\mu_{\text{3d}}}{\mu_{\text{4d}}}}
\Biggl[
2(-48g^2\pi^2 T + g^4 L_b T)^2 \nn\\
&\qquad\qquad + g^4 T^2 (48\pi^2 - g^2(L_b - 4) + 24\lambda)^2 \nn\\
&\qquad\qquad - 12g^2 T^2 (48\pi^2 - g^2 L_b) \nn\\
&\qquad\qquad\quad \times \Bigl(
  g^4(2 - 3L_b)
  + 6g^2 L_b \lambda
  + 2\lambda(8\pi^2 - 5L_b \lambda)
\Bigr) \nn\\
&\qquad\qquad + 36T^2 \Bigl(
  g^4(2 - 3L_b)
  + 6g^2 L_b \lambda
  + 2\lambda(8\pi^2 - 5L_b \lambda)
\Bigr)^2
\Biggr]
\Biggr\},\\
m_D^2
&= \frac{1}{3} g^2 T^2 + \frac{g^2}{144\pi^2} \left[ g^2 T^2 (7-L_b) + 12\lambda T^2 + 36 m^2 \right],\\
\kappa
&= 2g^2 T + \frac{g^2 T}{24\pi^2} \Bigl[
    + 24\lambda
    - g^2 (L_b - 4)
\Bigr].
\end{align}
The relevant constants are defined as
\bea
L_b&=&2\gamma_E-2\ln(4\pi)+\ln\parent{\frac{\mu_{\text{4d}}^2}{T^2}},\nn\\
L_f&=&L_b+4\ln 2,
\eea
where $\gamma_E\simeq0.577216$ is the Euler-Mascheroni constant and $A\simeq1.28243$ is the Glaisher-Kinkelin constant.

\subsection{SU(4) fundamental Higgs model}

We now turn our $SU(4)$ model of primary interest. Before gauge fixing, the bare 4d Euclidean Lagrangian for the general $SU(N)$ model is given by
\be
L_{\text{4d}}=\frac{1}{4}F_{\mu\nu}^aF_{\mu\nu}^a+(D_\mu\Phi)^\dagger(D_\mu\Phi)+m^2\Phi^\dagger\Phi+\lambda(\Phi^\dagger\Phi)^2+\sum_{i=1}^{N_f}\bar{\psi}_i(\gamma_\mu D_\mu+m_\psi)\psi_i,
\ee
where
\be
D_\mu=\partial_\mu-igA^a_\mu T^a,\quad F_{\mu\nu}^a=\partial_\mu A_\nu^a-\partial_\nu A_\mu^a+gf^{abc}A_\mu^b A_\nu^c,
\ee
and $A_\mu=A^a_\mu T^a$. Here, $T^a$ are the generators of $SU(N)$ in the fundamental representation, normalized as $\mathrm{Tr}[T^a T^b]=\half\delta^{ab}$. Furthermore, $\gamma_\mu$ denote the Euclidean Dirac matrices, which satisfy
\be
\gamma_\mu^\dagger=\gamma_\mu,\quad \{\gamma_\mu,\gamma_\nu\}=2\delta_{\mu\nu}.
\ee
We now specialize to the $N=4$ case. After dimensional reduction, the soft EFT Lagrangian reads
\bea
L_{\text{3d}}&=&\frac{1}{4}F_{ij}^aF_{ij}^a+(D_i\Phi_3)^\dagger(D_i\Phi_3)+m_3^2\Phi_3^\dagger\Phi_3+\lambda_3(\Phi_3^\dagger\Phi_3)^2+L_{\text{temporal}},\nn\\
L_{\text{temporal}}&=&\half(\cD_i^{ab} A_0^b)(\cD_i^{ac} A_0^c)+m_D^2\Tr A_0^2+\lambda_{A}\parent{\Tr A_0^2}^2+\bar{\lambda}_{A}\Tr A_0^4\nn\\
&&+\kappa_1\Phi_3^\dagger\Phi_3\Tr A_0^2+4\kappa_2\Phi_3^\dagger A_0^2\Phi_3,
\eea
where $\cD^{ab}_i=\delta^{ab}\partial_i-gf^{abc}A_i^c$. Note that we have two independent temporal scalar self-couplings for $N\geq 4$, whereas for $SU(2)$ and $SU(3)$, $\Tr A_0^4=\half\parent{\Tr A_0^2}^2$. The tree-level effective potential in terms of the real background field $\phi_3$ reads
\be
V^{\text{soft}}_{\text{eff,LO}}=\half m_3^2\phi_3^2+\frac{1}{4}\lambda_3\phi_3^4.
\ee
Following the same strategy as in the Abelian case, integrating out
massive gauge and temporal scalar modes introduces a barrier in the
supersoft effective potential,
\be
V^{\text{supersoft}}_{\text{eff,LO}}=\half m_{3}^2\phi_3^2+\frac{1}{4}\lambda_{3}\phi_3^4-\frac{1}{6\pi}\parent{6M_{V1}^3+M_{V2}^3}-\frac{1}{12\pi}\parent{8M_{T1}^3+6M_{T2}^3+M_{T3}^3},
\ee
where the field-dependent mass eigenvalues for the vector boson and temporal scalar in the broken phase are
\bea
\label{eq:SU4MassEigenvalue}
M_{V1}^2&=&\frac{1}{4}g_3^2\phi_3^2\nn\\
M_{V2}^2&=&\frac{3}{8}g_3^2\phi_3^2\nn\\
M_{T1}^2&=&m_D^2+\half\kappa_1\phi_3^2,\nn\\
M_{T2}^2&=&m_D^2+\half\parent{\kappa_1+2\kappa_2}\phi_3^2,\nn\\
M_{T3}^2&=&m_D^2+\half\parent{\kappa_1+3\kappa_2}\phi_3^2.
\eea
The 3d EFT parameters are given by
\begin{align}
    g_3^2&=g^2 T + \frac{g^4 T (8 + 87 L_b - 4 L_f N_f)}{96 \pi^2},\\
    \lambda_3&=\lambda T+\frac{1}{1024\pi^2}T\parent{g^4(66-99L_b)+720 g^2 L_b\lambda-1024 L_b\lambda^2)},\\
    m_3^2&= m^2 + \frac{5}{96} T^2 \left( 9 g^2 + 16 \lambda \right) \nn\\
    & \quad + \frac{5}{12582912 \pi^6} \Biggl\{ 
    98304 g^2 \pi^4 \Big( 3 L_b (3 m^2 - 5 \lambda T^2) + 5 \lambda T^2 (1 + 6 \gamma_E - 72 \ln A) \Big) \nn\\
    & \quad\quad - 524288 \pi^4 \lambda \Big( L_b (3 m^2 + \lambda T^2) + 3 \lambda T^2 (\gamma_E - 12 \ln A) \Big) \nn\\
    & \quad\quad + 2048 g^4 \pi^4 T^2 \Big( 621 + 873 \gamma_E + 8 N_f - 18 L_b (25 + 2 N_f) + 12 L_f N_f - 10476 \ln A \Big) \nn\\
    & \quad\quad - \ln\left(\frac{\mu_{\text{3d}}}{\mu_{\text{4d}}}\right) \Biggl[ 
    4 g^2 T^2 \Big( 7934 g^4 + 7680 g^2 \lambda + 6144 g^2 \pi^2 + 15360 \lambda \pi^2 \nn\\
    & \quad\quad\quad + 3 L_b (1361 g^4 + 3600 g^2 \lambda - 5120 \lambda^2) - 256 g^4 (L_f - 1) N_f \Big)\nn\\
    & \quad\quad\quad\quad \times\Big( 8 g^2 + 96 \pi^2 + 87 g^2 L_b - 4 g^2 L_f N_f \Big) \nn\\
    & \quad\quad\quad + 188 \Big( g^4 T (8 + 87 L_b - 4 L_f N_f) + 96 g^2 \pi^2 T \Big)^2\nn\\
    & \quad\quad\quad - T^2 \Big( 4608 (3 g^4 + 4 g^2 \lambda)^2 \nn\\
    & \quad\quad\quad\quad + 3 \big( 66 g^4 + 1024 \lambda \pi^2 + L_b (-99 g^4 + 720 g^2 \lambda - 1024 \lambda^2) \big)^2 \nn\\
    & \quad\quad\quad\quad + 192 g^2 (3 g^4 + 4 g^2 \lambda) \big( g^2 (73 + 174 L_b - 8 (L_f - 1) N_f) + 48 (4 \pi^2 + \lambda) \big) \nn\\
    & \quad\quad\quad\quad + 14 g^4 \big( g^2 (73 + 174 L_b - 8 (L_f - 1) N_f) + 48 (4 \pi^2 + \lambda) \big)^2 \Big) \Biggr] \Biggr\},\\
    m_D^2&=\frac{1}{6}(9+N_f)g^2 T^2 + \frac{g^2}{2304\pi^2} \Biggl[ 288 m^2 + 240\lambda T^2 \nn\\
    & \quad\quad+ g^2 T^2 \Bigl( 1503 + 26 N_f + 16 N_f^2 + 4(9 + N_f)(87 L_b - 4 N_f L_f) \Bigr) \Biggr],\\
    \kappa_1&=\frac{1}{16\pi^2}g^2 T(3g^2+4\lambda),\\
    \kappa_2&=\frac{1}{4}g^2 T+\frac{1}{768\pi^2}g^2 T\parent{g^2(73+174L_b+8N_f-8L_f N_f)+48\lambda}.
\end{align}

\section{First-order phase transition parameters and GW density}
\label{sec:FOPTPar}
\subsection{Nucleation rate} \label{sec:NuclRate}
The bubble nucleation rate at finite temperatures, defined as the transition probability per unit time and unit volume, is formally given by
\be
\Gamma(T)=A(T)e^{-S_b(T)},
\ee
where $S_b(T)$ is the thermal bounce action and $A(T)$ is a coefficient of dimension $T^4$. At high temperatures, the bounce action reduces to the 3d action:
\be
S_b(T)\approx\frac{1}{T}S_3(T)=\frac{4\pi}{T}\int dr\,r^2\left[\half\parent{\frac{d\phi_b}{dr}}^2+V_{\text{4d}}(\phi_b,T)\right],
\ee
where $\phi_b$ is the critical bubble that solves the classical equation of motion,
\be
\label{eq:bounceEOM}
\frac{d^2\phi_b}{dr^2}+\frac{2}{r}\frac{d\phi_b}{dr}-\left.\frac{\partial}{\partial\phi}V_{\text{4d}}(\phi,T)\right|_{\phi=\phi_b}=0,
\ee
with the boundary conditions
\be
\lim_{r\to\infty}\phi_b(r)=0,\quad\left.\frac{d\phi_b}{dr}\right|_{r=0}=0.
\ee
In the supersoft EFT, the bounce action is approximately the LO action at the nucleation scale,
\be
S_b(T)\approx S_{\text{nucl}}^{\text{LO}}=4\pi\int dr\,r^2\left[\half\parent{\frac{d\phi_{3,b}}{dr}}^2+V_{\text{3d}}(\phi_{3,b})\right],
\ee
with the 3d critical bubble $\phi_{3,b}$ satisfying the same equation of motion as in \eqref{eq:bounceEOM}, with the potential replaced according to $V_{\text{4d}}\to V_{\text{3d}}\equiv V_{\text{eff,LO}}^{\text{supersoft}}$.

\subsection{Basic nucleation parameters} \label{sec:NuclPars}
The inverse duration of a FOPT is defined via
\be
\beta(t)\equiv\frac{d}{dt}\ln\Gamma,
\ee
which, during radiation domination, can be approximated as
\be
\beta(t)\simeq-\frac{dS_b}{dt}\quad\leadsto\quad\frac{\beta(T_*)}{H(T_*)}\simeq T_*\left.\frac{dS_b}{dT}\right|_{*},
\ee
provided that $S_*\equiv S_b(T_*)\gg 1$ and $\beta(T_*)/H(T_*)\gg 1$.
As customary, we employ the dimensionless quantity
\be
\frac{\beta}{H_*}\equiv\frac{\beta(T_*)}{H(T_*)}.
\ee

The number of bubbles nucleated within a Hubble horizon is given by
\be
N(T)=\int_{t_c}^t dt'\frac{\Gamma(t')}{H(t')^3}=\int_T^{T_c}\frac{dT'}{T'}\frac{\Gamma(T')}{H(T')^4},
\ee
where $T_c$ denotes the critical temperature at which $\Gamma(T_c)=0$. The onset of nucleation is conventionally defined by the condition $N(T_*)=1$, namely
\be
1=\int_{T_*}^{T_c}\frac{dT}{T}\frac{A(T)}{H(T)^4}e^{-S_b(T)}.
\ee
Since the bounce action is typically huge and steep, one can approximate the above criterion as
\be
S_*\simeq141+\ln\parent{\frac{A(T)}{T^4}}-4\ln\parent{\frac{T_*}{100\GeV}}-\ln\parent{\frac{\beta/H_*}{100}}.
\ee
For a sufficiently large and steep bounce action, the effect of the prefactor on the nucleation temperature becomes subdominant, and one may therefore approximate $A(T)\sim T^4$. With this approximation, the nucleation temperature is determined by the condition $K(T_*)=0$, where we define the nucleation threshold function
\be
\label{eq:K-threshold}
K(T)\equiv S_b(T)-141+4\ln\parent{\frac{T}{100\GeV}}+\ln\parent{\frac{\beta(T)/H(T)}{100}}.
\ee
We have verified that variations of $\Delta K=\pm 5$ from the
$\ln(A(T)/T^4)$ term induce only percent-level relative deviations in
the nucleation temperature and the corresponding PT parameters across
nearly all benchmark points considered.
The only exception we encountered is the BP A$9'$ in the $U(1)$ model,
where $\alpha_\theta$ changes by about $50\%$ (while the variations of
$T_*$ and $\beta/H_*$ remain below $5\%$ even in this case); this BP
has the lowest nucleation temperature relative to $v_D$ and a fairly
flat bounce action around this temperature.

For a fast PT, the nucleation temperature is a reasonable measure for
the characteristic time of GW production. However, in a slow or strongly
supercooled PT, bubble collisions occur long after nucleation. In such
cases, a more appropriate measure is the percolation temperature, at which a reasonable fraction of the Universe has transitioned to the true vacuum \cite{Huber:2007vva}. Here, we take the nucleation temperature, $T_n=T_*$, as the relevant reference temperature.

We use the matching relations
\bea \label{eq:3d4dMatching}
V_{\text{4d}}&\simeq& T(V_{\text{3d}}+f),\\
\phi_4&\simeq& \sqrt{T}\phi_3,
\eea
between the 3d and 4d effective potentials and background fields \cite{Croon:2020cgk},
where the first relation is valid up to $\cO(g^3)$, while the second holds up to $\cO(g^2)$. Note that in the 4d effective potential we have included the coefficient of the unit operator $f$ \cite{Braaten:1995cm}, or the hard mode contribution to the symmetric phase pressure. The leading-order contribution reads
\be
Tf_{\text{LO}}(T)=-p_{\text{LO}}(T)=-g_*\frac{\pi^2 T^4}{90}
\ee
with $g_*=106.75+g_{*,D}$.

The strength of the phase transition \eqref{eq:alpha_theta2} is then quantified in terms of $V_{\text{4d}}$,
\be
\label{eq:alpha_theta3}
\alpha_\theta=\frac{1}{\rho_{\text{rad}}}\left[DV_{\text{4d}}(T_n)-\frac{T_n}{4}D\parent{\pdv{V_{\text{4d}}}{T}}(T_n)\right],
\ee
where the radiation energy density is given by
\be
\rho_{\text{rad}}=g_*\frac{\pi^2 T^4}{30}.
\ee
Here, $DX(T)\equiv X_s(T)-X_b(T)$ denotes the difference in the quantity $X$ between the symmetric and broken phases at the same temperature $T$, as defined in \eq{eq:DeltaX}.

\subsection{Computation of the bubble wall velocity}
\label{sec:WallVelocity}
As the dark gauge symmetry is broken at a scale below the temperature
$T_\text{eq}$ where the Higgs portal coupling becomes ineffective, the
dark sector is in thermal equilibrium with the SM particles.  Thus, the
thermal bath consists of all SM and dark sector particles with masses smaller than $T_n$.

For the purposes of the calculation of the bubble wall velocity $\xi_w$, the only degrees of
freedom out of equilibrium are the dark gauge bosons which become massive, since these are
the only fields with strong couplings to the scalar that breaks the dark
gauge symmetry.
We compute the wall velocity within the Local Thermal Equilibrium (LTE)
approximation using the code snippet provided in Ref.~\cite{Giese:2020znk}.
The input parameters for the computation (determined by the model)
are the enthalpy ratio $\Psi_n=w_b(T_n)/w_s(T_n)$,
the PT strength $\alpha_{\bar\theta}$ defined via the pseudotrace
$\bar\theta$ in \eq{eq:alpha_theta_bar},
and the sound speed $c_{s,-}^2$ and $c_{s,+}^2$ in the symmetric and broken phase, respectively.
We provide further details and definitions in \Appref{eq:details_wall_velocity}.

In the LTE framework, detonation solutions are considered as unstable
because the pressure decreases with increasing wall velocity.
Consequently, we restrict our analysis to deflagration and hybrid-type
solutions.
For fixed $c_{s,\pm}^2$ and $\Psi_n$, such solutions exist only for 
$\alpha^{\rm def}_{\min}<\alpha_{\bar\theta}<\alpha^{\rm hyb}_{\max}$~\cite{Ai:2023see}.
At $\alpha^{\rm def}_{\min}$ the pressure difference between the phases vanishes at $T_n$; for
$\alpha_{\bar\theta}\le\alpha^{\rm def}_{\min}$ the broken phase is not favored at $T_n$ within
this description, and no bubble can expand.
At $\alpha^{\rm hyb}_{\max}$, the hybrid solution reaches the Jouguet velocity $\xi_J$;
for $\alpha_{\bar\theta}>\alpha^{\rm hyb}_{\max}$, hydrodynamic obstruction, i.e., the
friction arising from the inhomogeneous temperature distribution across the wall, can
no longer balance the driving pressure. Since no stable detonation exists in LTE, the wall runs
away~\cite{Ai:2023see,Ai:2024shx}. This signals the breakdown of LTE at ultrarelativistic speeds;
out-of-equilibrium friction, absent in LTE, is then expected to stop the
acceleration~\cite{Krajewski:2024gma}. The resulting terminal velocity
cannot be determined within LTE.

\subsection{GW density} \label{sec:GWDensity}
To determine the GW signal predicted by our models and to compare with
the reach of GW experiments, we use the templates of
Ref.~\cite{Caprini:2024hue} for the GW spectra from sound waves and
magnetohydrodynamic turbulence, the dominant contributions for weak
phase transitions ($\alpha_\theta\lesssim1$).
We implement the fitting formulae of Ref.~\cite{Espinosa:2010hh} for the
hydrodynamic efficiency factor in the different wall-velocity regimes
(see \Appref{app:Efficiency} for details of the computation).

The GW spectrum from each production mechanism is modeled as a double
broken power law (DBPL) \cite{Caprini:2024hue},
\begin{equation}
\Omega_\text{GW}^\text{DBPL}(f) =
\mathcal{N} \, \Omega_\text{int}
\left(\frac{f}{f_1}\right)^{n_1}
\left[1+\left(\frac{f}{f_1}\right)^{a_1}\right]^{-\frac{n_1-n_2}{a_1}}
\left[1+\left(\frac{f}{f_2}\right)^{a_2}\right]^{-\frac{n_2-n_3}{a_2}},
\label{eq:DBPL}
\end{equation}
where $f$ is the GW frequency, $\mathcal{N}$ is a normalization factor,
$\Omega_\text{int}$ is the integrated GW energy density, and $f_{1,2}$
are the positions of the spectral breaks.  The total signal is the sum
of the sound-wave and magnetohydrodynamic turbulence contributions.  Depending on the
production mechanism, the values of and relations between the parameters
in \eq{eq:DBPL} vary.  A concise collection of all relevant relations,
using the same notation as this work, can be found in Ref.~\cite{AbdusSalam:2026gwj}.
We fix the fraction of energy converted into turbulent motion to
$\varepsilon = 0.05$.
The values of the spectral slopes $n_{1,2,3}$ and smoothness parameters
$a_{1,2}$ are given in \Tabref{tab:spectral_indices}.

\begin{table}
\centering
\begin{tabular}{lccccc}
\toprule
Source & $n_1$ & $n_2$ & $n_3$ & $a_1$ & $a_2$ \\
\midrule
Sound waves \cite{Jinno:2022mie} & 3 & 1 & $-3$ & 2 & 4 \\
Turbulence \cite{Caprini:2024hue} & 3 & 1 & $-8/3$ & 4 & 2.15 \\
\bottomrule
\end{tabular}
\caption{Spectral slopes and smoothness parameters used in \eq{eq:DBPL}.
}
\label{tab:spectral_indices}
\end{table}

\section{Results} \label{sec:Results}

\subsection{Abelian Higgs model}
\begin{figure}
    \centering
    \includegraphics[width=\linewidth]{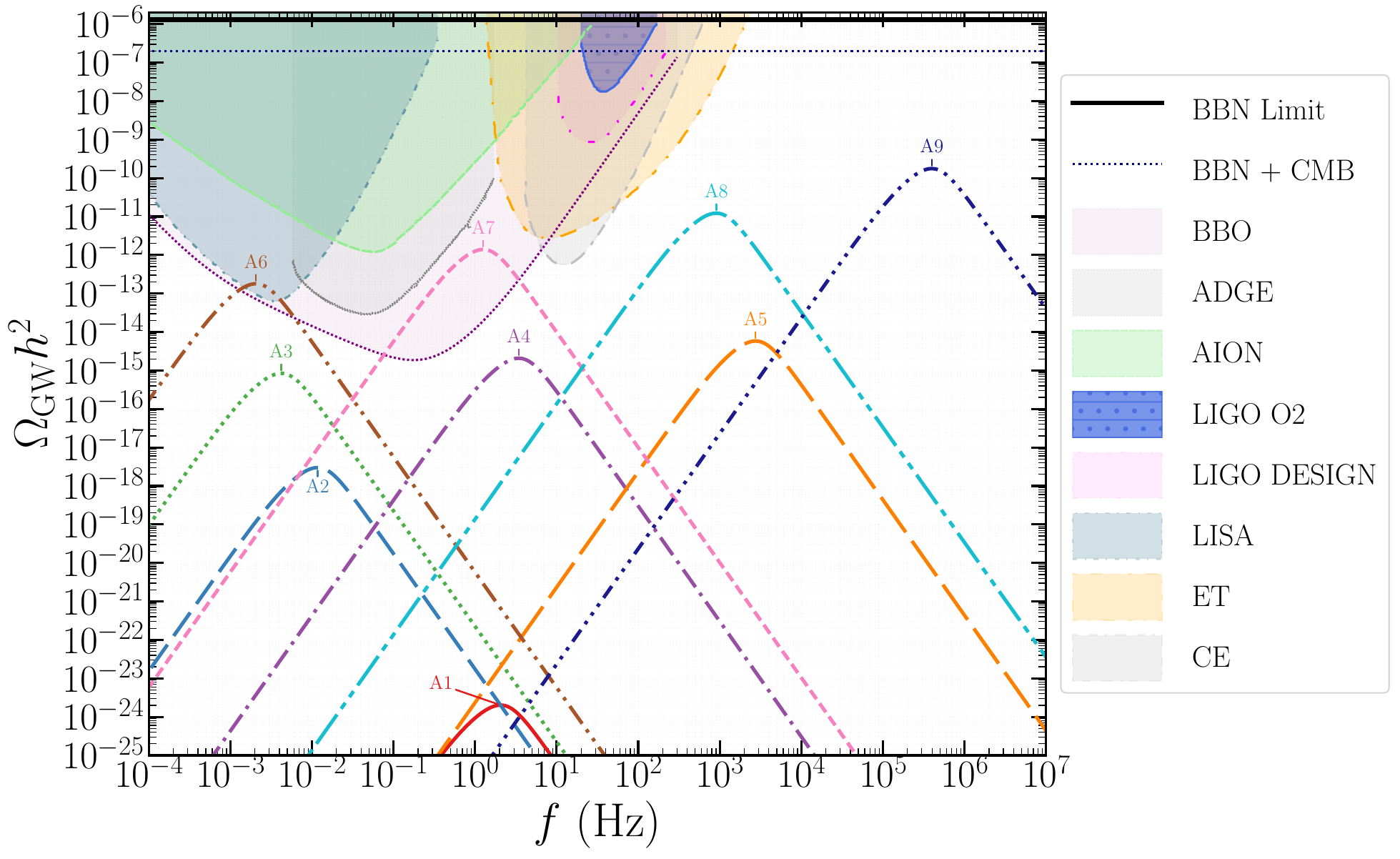}
    \caption{GW density spectra for the $U(1)$ benchmark points A1 to A9
computed using the 3d approach with $\mu_\text{4d}=\pi T$. Filled regions denote the power-law-integrated sensitivity curves (PLISC) of ongoing and proposed experiments.}
    \label{fig:U1_GW_experiments_appr}
\end{figure}

The generic Abelian case is a well-studied model, which we present here
both for validation of our analysis and for comparison to the
computation of nucleation parameters in the 4d theory. To begin with,
we define 9 benchmark points (BP) A1 to A9 with different
symmetry-breaking scales and couplings in \Tabref{tab:U1BP}, which we
studied with the 3d reduction approach using the standard value
$\mu_{4d}=\pi T$ for the hard matching scale.  The table also shows the
resulting FOPT parameters.  The corresponding GW spectra are shown in
\Figref{fig:U1_GW_experiments_appr}.

\begin{figure}
    \centering
    \includegraphics[width=\linewidth]{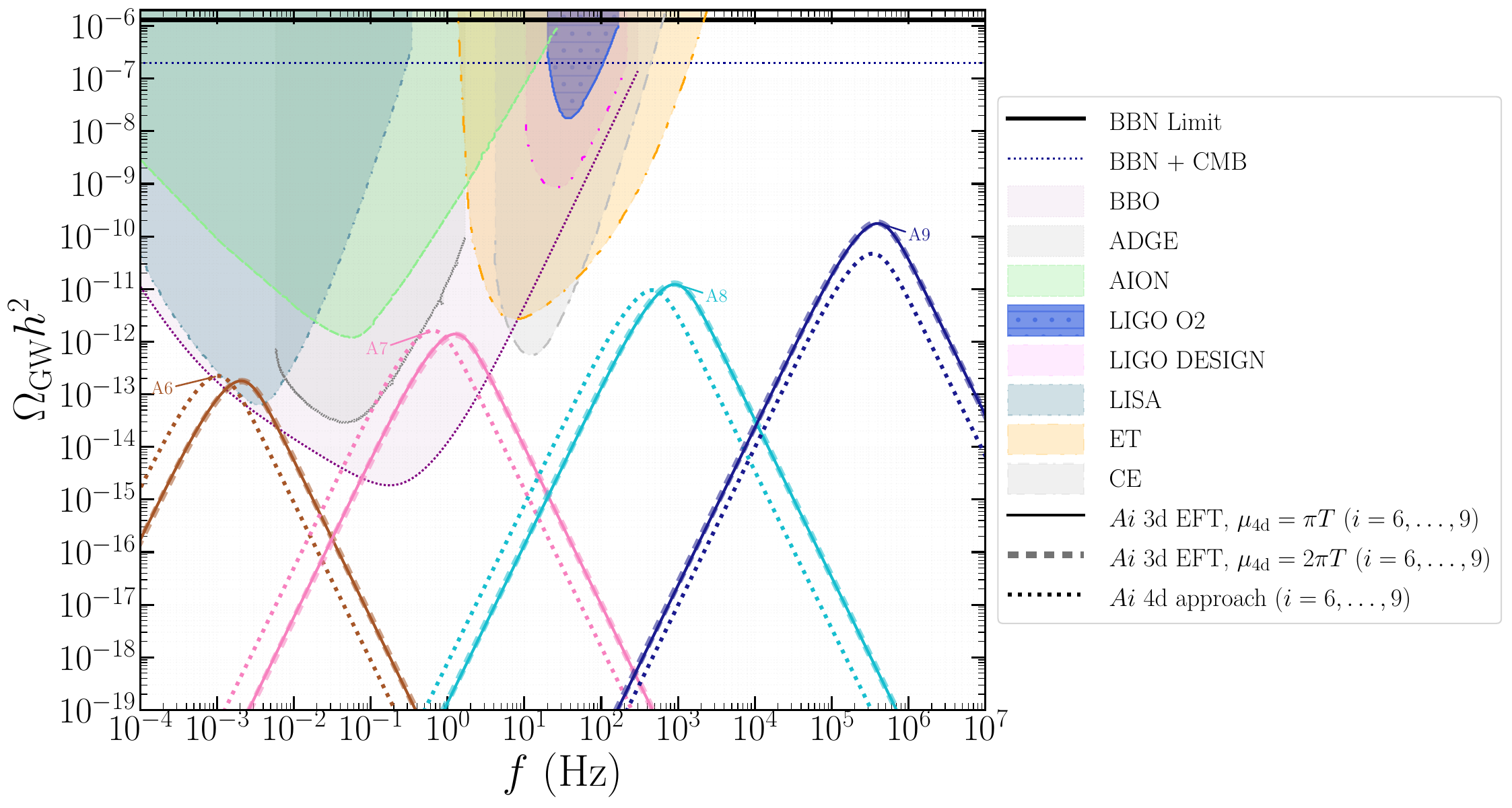}
    \caption{GW density for the $U(1)$ benchmark points A6 to A9 comparing the 3d reduction (for two different matching scales $\mu_{4d}=\pi T$ and $\mu_{4d}=2\pi T$) and the 4d approach.}
    \label{fig:U1_GW_experiments}
\end{figure}

Benchmark points A6 to A9 correspond to BP from our earlier analysis
\cite{Kersten:2024ucm}, which employed the 4d approach.
Table~\ref{tab:U1BP} includes the BP from that analysis as
BP $\overline{\text{A6}}$--$\overline{\text{A9}}$, together with the
resulting nucleation temperature, $\alpha_\theta$, and $\beta/H_*$.  We
observe the largest differences between 3d and 4d results for the
strength of the phase transition, which can vary by a factor of $2$.
However, there is no unique direction of the shift -- for symmetry breaking
at lower scales, $\alpha_\theta$ computed in the 4d approach is larger,
but the opposite is true for the BP with the largest value of $v_D$.
The difference is smaller but still substantial for the nucleation
temperature, which is consistently smaller in the 4d approach.
The inverse duration of the FOPT is least affected by the choice of
method, with the 4d calculation resulting in values that are larger by
up to about $20\%$.  The different nuclation parameters lead to
noticeable differences in the GW spectra, as we can see in 
\Figref{fig:U1_GW_experiments}.

As the hard matching scale is not a physical parameter, its value does
not have an impact on observables in principle.  However, perturbative
calculations neglect higher loop orders, which introduces a dependence
on the matching scale.  This dependence can be used to estimate the
theoretical uncertainty due to the neglected higher orders.  Therefore,
we also consider the four BP A6$'$--A9$'$ where we perform the
computations with $\mu_{4d}=2\pi T$, i.e., twice as large as for BP
A6--A9.  From \Tabref{tab:U1BP} and \Figref{fig:U1_GW_experiments}, we
see that this scale variation leads to minimal changes in the Abelian
Higgs model.

\begin{table}
    \centering
    \small
    \setlength{\tabcolsep}{4pt}
    \begin{tabular}{llcccccccc}
        \toprule
        \multirow{2}{*}{\makecell{Framework/\\Matching scale}} & \multirow{2}{*}{BP} & \multirow{2}{*}{$v_D/\text{GeV}$} & \multirow{2}{*}{$g$} & \multirow{2}{*}{$\lambda$} & \multirow{2}{*}{$T_n/v_D$} & \multirow{2}{*}{$\alpha_\theta$} & \multirow{2}{*}{$\alpha_{\bar{\theta}}$} & \multirow{2}{*}{$\beta/H_*$} & \multirow{2}{*}{$\xi_w$} \\
        & & & & & & & & & \\
        \midrule
        \multirow{5}{*}{\makecell{3d EFT \\ $\mu_{4d} = \pi T$}} 
        & A1 & $10^3$    & $0.75$ & $0.1$     & $0.853$ & $2.53\times 10^{-4}$ & $2.50\times 10^{-4}$ & $5.55\times 10^4$ & $0.546$ \\
        & A2 & $10^3$    & $0.75$ & $0.01$    & $0.387$ & $8.12\times 10^{-3}$ & $6.17\times 10^{-3}$ & $1270$            & $\approx 1$ \\
        & A3 & $10^3$    & $0.75$ & $0.004$   & $0.282$ & $0.0343$            & $0.0228$            & $624$             & $\approx 1$ \\
        & A4 & $10^6$    & $0.75$ & $0.004$   & $0.269$ & $0.0422$            & $0.0280$            & $534$             & $\approx 1$ \\
        & A5 & $10^9$    & $0.75$ & $0.004$   & $0.254$ & $0.0541$            & $0.0355$            & $453$             & $\approx 1$ \\
        \midrule
        \multirow{4}{*}{\makecell{3d EFT \\ $\mu_{4d} = \pi T$}} 
        & A6 & $10^3$    & $0.95$ & $10^{-3}$ & $0.263$ & $0.0715$            & $0.0455$            & $238$             & $0.726$ \\
        & A7 & $10^6$    & $0.95$ & $10^{-3}$ & $0.230$ & $0.140$             & $0.0885$            & $174$             & $0.760$ \\
        & A8 & $10^9$    & $0.95$ & $10^{-3}$ & $0.193$ & $0.393$             & $0.221$             & $130$             & $0.662$ \\
        & A9 & $10^{12}$ & $0.95$ & $10^{-3}$ & $0.154$ & $2.20$              & $2.37$              & $108$             & - \\
        \midrule
        \multirow{4}{*}{\makecell{3d EFT \\ $\mu_{4d} = 2\pi T$}} 
        & A6$^\prime$ & $10^3$    & $0.95$ & $10^{-3}$ & $0.268$ & $0.0717$            & $0.0455$            & $239$             & $0.727$ \\
        & A7$^\prime$  & $10^6$    & $0.95$ & $10^{-3}$ & $0.235$ & $0.139$             & $0.0880$            & $174$             & $0.763$ \\
        & A8$^\prime$  & $10^9$    & $0.95$ & $10^{-3}$ & $0.196$ & $0.388$             & $0.220$             & $129$             & $0.671$ \\
        & A9$^\prime$  & $10^{12}$ & $0.95$ & $10^{-3}$ & $0.156$ & $2.15$              & $2.34$              & $105$             & - \\
        \midrule
        \multirow{4}{*}{\makecell{4d approach \\ -}} 
        & $\overline{\text{A6}}$ & $10^3$    & $0.95$ & $10^{-3}$ & $0.18$  & $0.13$              &                     & $240$             & - \\
        & $\overline{\text{A7}}$ & $10^6$    & $0.95$ & $10^{-3}$ & $0.15$  & $0.23$              &                     & $180$             & - \\
        & $\overline{\text{A8}}$ & $10^9$    & $0.95$ & $10^{-3}$ & $0.13$  & $0.44$              &                     & $150$             & - \\
        & $\overline{\text{A9}}$ & $10^{12}$ & $0.95$ & $10^{-3}$ & $0.11$  & $0.95$              &                     & $130$             & - \\
        \bottomrule
    \end{tabular}
    \caption{Benchmark points for the $U(1)$ case without fermions
    ($N_f=0$) with model parameters defined at the reference scale $\mu_\text{ref}=v_D$, and
    resulting nucleation parameters. In cases with $\xi_w \approx 1$,
    the computation is not accurate because of runaway bubble walls. A dash
    ``-'' indicates that the wall velocity could not be calculated at all.
    Note that all variations of the BP
    A6--A9 are the same parameter space point, with the results calculated
    in different ways.}
    \label{tab:U1BP}
\end{table}

\begin{figure}
    \centering
    \includegraphics[width=1\linewidth]{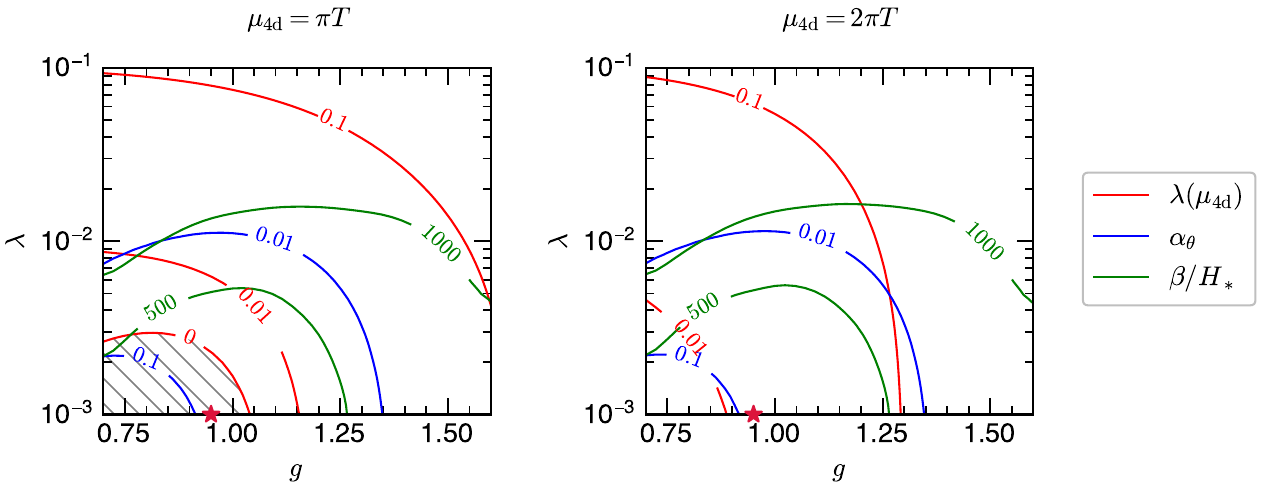}
    \caption{Nucleation parameters $\alpha_\theta$ and $\beta/H_*$
	as well as quartic coupling at the hard matching scale for the
    $U(1)$ model, as functions of the values of the couplings $g$ and
	$\lambda$ at the reference scale $\mu_\text{ref}=v_D=10^3\GeV$. The
	plot on the left corresponds to $\mu_\text{4d}=\pi T$ and the plot
	on the right to $\mu_\text{4d}=2 \pi T$. The hatched area is excluded
    due to negative values of $\lambda(\mu_\text{4d})$.}
\label{fig:U1_hard_scales_test}
\end{figure}

Varying the hard matching scale has a larger impact on the allowed
parameter space in the $U(1)$ case.
A consistent theory requires a stable potential for all temperatures,
i.e., $\lambda>0$.  As the quartic coupling increases with energy, this
constraint is most stringent at the lowest scale where it is a
physically meaningful parameter, which is the hard matching scale.
Hence, we impose the constraint $\lambda(\mu_\text{4d})>0$, which leaves
some uncertainty, though, since the matching scale itself is not
entirely fixed.  We see this in \Figref{fig:U1_hard_scales_test}, where
the left plot was obtained with the standard choice $\mu_\text{4d}=\pi T$
and includes a hatched region that is excluded due to
$\lambda(\mu_\text{4d})>0$.  Such an excluded region is not visible in
the right plot, where we used $\mu_\text{4d}=2\pi T$, which reduces the
energy interval in which $\lambda$ runs and shifts the excluded region
to smaller values of $\lambda$ than those displayed in the figure.
As a consequence, parameter space regions with small values of
$|\lambda(\mu_\text{4d})|$ should be regarded with caution.
We note that BP A6--9 lie in the region where $\lambda(\mu_{\text{4d}})<0$,
whereas $\lambda(\mu_{\text{4d}})>0$ for A6$'$--9$'$ due to the larger
matching scale $\mu_\text{4d}$.
They have been included mainly to compare to the results of the 4d approach in our previous paper.

Finally, \Figref{fig:U1_hard_scales_test} also illustrates the
dependence of the FOPT parameters $\alpha_\theta$ and $\beta/H_*$ on the
gauge and quartic coupling.  In most of the parameter space, the phase
transition strength and duration increase for decreasing values of the
couplings.

\subsection{$SU(4)$ fundamental Higgs model}
The main purpose of our study was the impact of non-Abelian groups, for
which we have chosen $SU(4)$ broken to $SU(3)$ by a scalar transforming
under the funamental representation.
In \Tabref{tab:SU4BP_Nf1} we present BP for this model with one dark
quark, $N_f=1$, and different values of the symmetry-breaking scale
$v_D$, at which the gauge coupling is fixed to the value given in
\Tabref{tab:gAtv4} by \eq{eq:g2vD}.
As before, the unprimed (B1--B5) and primed BP (B1$'$--B7$'$) correspond to different choices of the hard matching scale, $\mu_{\text{4d}}=\pi T$ and $\mu_{\text{4d}}=2\pi T$, respectively. 

The tabulated data also include the four-dimensional vacuum expectation
value normalized to the critical temperature $\expval{\phi_4(T_c)}/T_c$,
which approximately scales with $\alpha_\theta$ and thus serves as an
additional measure of the PT strength.  Furthermore, we list the runaway
boundary $\alpha_\infty$ defined in \eq{eq:alpha_inf} and the kinetic
energy fraction $K$ evaluated within the bag model approximation, as
given in \eq{eq:kin-fraction-bag}.

Note that two distinct runaway criteria enter our analysis. The condition
$\alpha_{\bar\theta}>\alpha_{\max}^{\rm hyb}$ of
\Secref{sec:WallVelocity} is a statement within LTE
hydrodynamics; in this case, the hydrodynamic obstruction can no
longer balance the driving pressure, no deflagration or hybrid solution exists, and the
wall is accelerated beyond the Jouguet velocity \cite{Ai:2023see,Ai:2021kak}.
In contrast, the condition $\alpha_{\bar\theta}>\alpha_\infty$ concerns
the out-of-equilibrium friction on a wall that 
has already exceeded the Jouguet velocity;
for $\gamma_w\gg1$, the pressure exerted by
particles that become massive across the wall saturates,
and $\alpha_\infty$ is this
maximal pressure normalized to the radiation energy density.
Since the wall
has to overcome both obstacles, a true runaway requires
$\alpha_{\bar\theta}>\max\big(\alpha_{\max}^{\rm hyb},\,\alpha_\infty\big)$~\cite{Ai:2021kak}.%
\footnote{In Refs.~\cite{Bodeker:2009qy,Espinosa:2010hh}, $\alpha_\infty$ is compared with
the released vacuum energy normalized to $\rho_{\rm rad}$, which coincides with
$\alpha_\theta$ and $\alpha_{\bar\theta}$ in the bag model. We use $\alpha_{\bar\theta}$ in
both criteria for consistency with the LTE analysis.}

For BP B1--B5 and B1$'$--B5$'$, we find
$\alpha_{\min}^{\rm def}<\alpha_{\bar\theta}<\alpha_{\max}^{\rm hyb}$.
Consequently, the wall
velocity can be obtained from a deflagration or hybrid solution in the LTE approximation.
Moreover, $\alpha_{\bar\theta}<\alpha_\infty$ for all of these points, so the wall would
not run away even in the absence of hydrodynamic obstruction.
For $\mu_{\rm 4d}=2\pi T$, we
include BP B6$'$ and B7$'$, which yield $\alpha_{\bar\theta}\gtrsim1$ and
$\alpha_{\bar\theta}>\alpha_\infty$, and we therefore predict runaway walls. In this regime,
the enthalpy density becomes negative, preventing a consistent determination of the wall velocity within the LTE approximation.

\begin{table}
    \centering
    \small
    \setlength{\tabcolsep}{4pt}
    \begin{tabular}{cccccccccccc}
        \toprule
        BP & $v_D/\text{GeV}$ & $g$ & $\lambda$ & $T_n/v_D$ & $\langle\phi_4(T_c)\rangle/T_c$ 
        & $\alpha_\theta$ & $\alpha_{\bar{\theta}}$ & $\alpha_\infty$ & $\beta/H_*$ & $\xi_w$ & $K$ \\
        \midrule
        B1 & \multirow{2}{*}{$10^2$} & \multirow{2}{*}{$1.29$} & \multirow{2}{*}{$0.0259$} 
        & $0.217$ & $2.81$ & $0.0384$ & $0.0347$ & $0.0733$ & $3500$ & $0.532$ & $0.00592$ \\
        B1$^\prime$ & & & & $0.213$ & $4.12$ & $0.187$  & $0.166$  & $0.233$  & $1700$ & $0.520$ & $0.0551$ \\
        \addlinespace
        \hline
        \addlinespace
        B2 & \multirow{2}{*}{$10^3$} & \multirow{2}{*}{$1.05$} & \multirow{2}{*}{$0.0147$} 
        & $0.191$ & $3.98$ & $0.0893$ & $0.0754$ & $0.138$  & $2060$ & $0.572$ & $0.0232$ \\
        B2$^\prime$ & & & & $0.189$ & $4.85$ & $0.237$  & $0.189$  & $0.271$  & $1520$ & $0.550$ & $0.0701$ \\
        \addlinespace
        \hline
        \addlinespace
        B3 & \multirow{2}{*}{$10^4$} & \multirow{2}{*}{$0.911$} & \multirow{2}{*}{$0.00941$} 
        & $0.171$ & $4.86$ & $0.147$  & $0.116$  & $0.196$  & $1790$ & $0.595$ & $0.0441$ \\
        B3$^\prime$ & & & & $0.170$ & $5.54$ & $0.303$  & $0.219$  & $0.317$  & $1530$ & $0.567$ & $0.0873$ \\
        \addlinespace
        \hline
        \addlinespace
        B4 & \multirow{2}{*}{$10^5$} & \multirow{2}{*}{$0.815$} & \multirow{2}{*}{$0.00667$} 
        & $0.158$ & $5.53$ & $0.197$  & $0.146$  & $0.237$  & $1810$ & $0.610$ & $0.0609$ \\
        B4$^\prime$ & & & & $0.157$ & $6.09$ & $0.344$  & $0.232$  & $0.343$  & $1640$ & $0.582$ & $0.0961$ \\
        \addlinespace
        \hline
        \addlinespace
        B5 & \multirow{2}{*}{$10^6$} & \multirow{2}{*}{$0.744$} & \multirow{2}{*}{$0.00523$} 
        & $0.151$ & $5.95$ & $0.209$  & $0.152$  & $0.244$  & $1920$ & $0.622$ & $0.0655$ \\
        B5$^\prime$ & & & & $0.150$ & $6.41$ & $0.321$  & $0.216$  & $0.324$  & $1840$ & $0.604$ & $0.0924$ \\
        \addlinespace
        \hline
        \addlinespace
        B6$^\prime$ & \multirow{2}{*}{$10^3$} & $0.8$ & $0.004$ & $0.127$ & $7.63$ & $2.10$ & $2.38$  & $1.07$ & $1340$ & - & - \\
        B7$^\prime$ &  & $1.1$ & $0.01$ & $0.159$ & $5.91$ & $1.16$  & $1.36$ & $0.763$ & $931$ & - & -\\
        \bottomrule
    \end{tabular}
    \caption{Benchmark points for the $SU(4)$ model with $N_f=1$.
    For BP B1--B5, we used the hard matching scale $\mu_{\text{4d}}=\pi T$.
    For BP B1$'$--B7$'$, $\mu_{\text{4d}}=2\pi T$.
    A dash ``-'' means that it was not possible to calculate the relevant quantity.}
    \label{tab:SU4BP_Nf1}
\end{table}

\begin{figure}
    \centering
    \includegraphics[width=\linewidth]{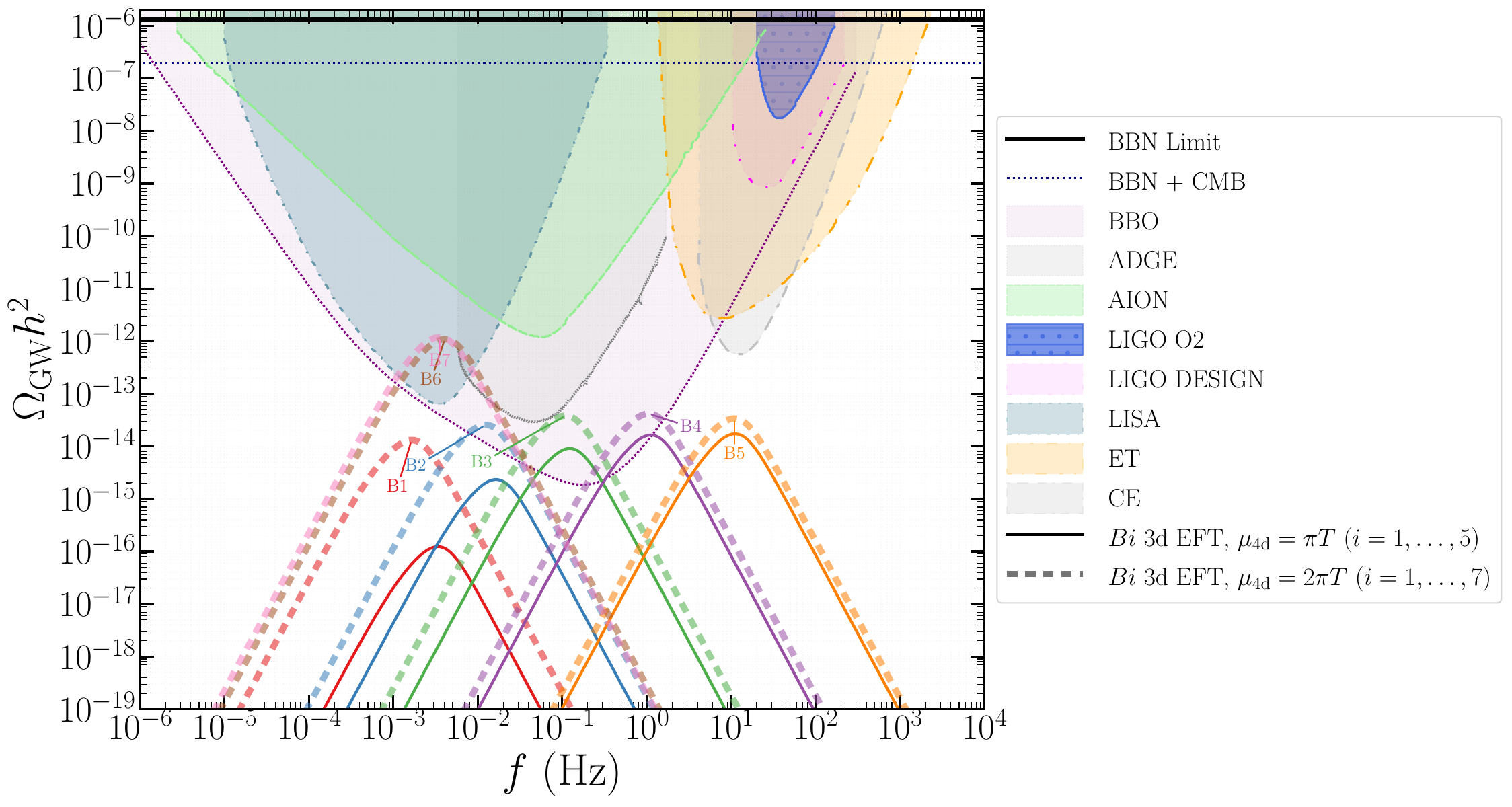}
    \caption{Gravitational wave density spectra for the $SU(4)$
    benchmark points in \Tabref{tab:SU4BP_Nf1}, computed using the 3d
    approach with two different hard matching scales.}
    \label{fig:SU4_Nf1_GW_experiments}
\end{figure}

The corresponding GW spectra are presented in
\Figref{fig:SU4_Nf1_GW_experiments}. We observe that the choice of the
hard matching scale plays a much more important role than in the $U(1)$
case.  There is a significant quantitative difference in the GW density,
which becomes the more pronounced the smaller the symmetry-breaking
scale is.  In the most drastic case, with $v_D=10^2\GeV$, the peak
density of the GW spectrum is two orders of magnitude larger for BP B1
than for BP B1$'$.  A large difference can also be found in the 
nucleation parameters $\alpha$ and $\beta/H_*$ in \Tabref{tab:SU4BP_Nf1}.

Comparing to planned and proposed experiments, we see that BBO could
be sensitive to symmetry-breaking scales between roughly $1$ and $100\TeV$.
A FOPT at the TeV scale might be observable by LISA and potentially ADGE,
albeit only in the fairly optimistic cases of BP B6$'$ and B7$'$ with
large values of $\alpha$.

In order to investigate the effect of adding dark fermions,
we define BP for fixed $v_D=10^6\GeV$ and varying $N_f$
in \Tabref{tab:SU4BP_v1e+6GeV}, again choosing the gauge couplings
according to \Tabref{tab:gAtv4}.  Benchmark points C1--C3 and
C1$'$--C3$'$ correspond to a hard matching scale $\mu_{\text{4d}}=\pi T$
and $\mu_{\text{4d}}=2\pi T$, respectively.  The wall velocity can be
computed in the LTE approximation for all BP and remains at a value
$\xi_w \approx 0.6$, showing no strong dependence on $N_f$.  From the
values of $\alpha$, $\braket{\phi_4(T_c)}/T_c$, and $K$ listed in
\Tabref{tab:SU4BP_v1e+6GeV}, we see that increasing the number of
fermions weakens the PT strength.

\begin{table}
    \centering
    \small
    \setlength{\tabcolsep}{4pt}
    \begin{tabular}{cccccccccccc}
        \toprule
        BP & $N_f$ & $g$ & $\lambda$ & $T_n/v_D$ & $\langle\phi_4(T_c)\rangle/T_c$ 
        & $\alpha_\theta$ & $\alpha_{\bar{\theta}}$ & $\alpha_\infty$ & $\beta/H_*$ & $\xi_w$ & $K$ \\
        \midrule
        C1 & \multirow{2}{*}{$2$} & \multirow{2}{*}{$0.769$} & \multirow{2}{*}{$6.69\times 10^{-3}$} & $0.165$ & $5.20$ & $0.117$ & $0.0918$ & $0.156$ & $2080$ & $0.616$ & $0.0366$\\
        C1$^{\prime}$ &                   &                   &                   & $0.165$ & $5.63$ & $0.169$ & $0.128$ & $0.202$ & $1960$ & $0.614$ & $0.0531$\\
        \addlinespace
        \hline
        \addlinespace
        C2 & \multirow{2}{*}{$4$} & \multirow{2}{*}{$0.828$} & \multirow{2}{*}{$8.56\times 10^{-3}$} & $0.176$ & $4.67$ & $0.0798$ & $0.0654$ & $0.113$ & $2090$ & $0.608$ & $0.0238$\\
        C2$^{\prime}$ &                   &                   &                   & $0.176$ & $5.10$ & $0.118$ & $0.0935$ & $0.150$ & $1910$ & $0.611$ & $0.0366$\\
        \addlinespace
        \hline
        \addlinespace
        C3 & \multirow{2}{*}{$6$} & \multirow{2}{*}{$0.904$} & \multirow{2}{*}{$0.0112$} & $0.187$ & $4.13$ & $0.0554$ & $0.0472$ & $0.0822$ & $2170$ & $0.597$ & $0.0149$\\
        C3$^{\prime}$ &                   &                   &                   & $0.188$ & $4.58$ & $0.0846$ & $0.0698$ & $0.114$ & $1880$ & $0.603$ & $0.0250$\\
        \bottomrule
    \end{tabular}
    \caption{Benchmark points for the $SU(4)$ model with $v_D=10^6\GeV$
    and varying numbers of dark quarks.}
    \label{tab:SU4BP_v1e+6GeV}
\end{table}

\begin{figure}
    \centering
    \includegraphics[width=\linewidth]{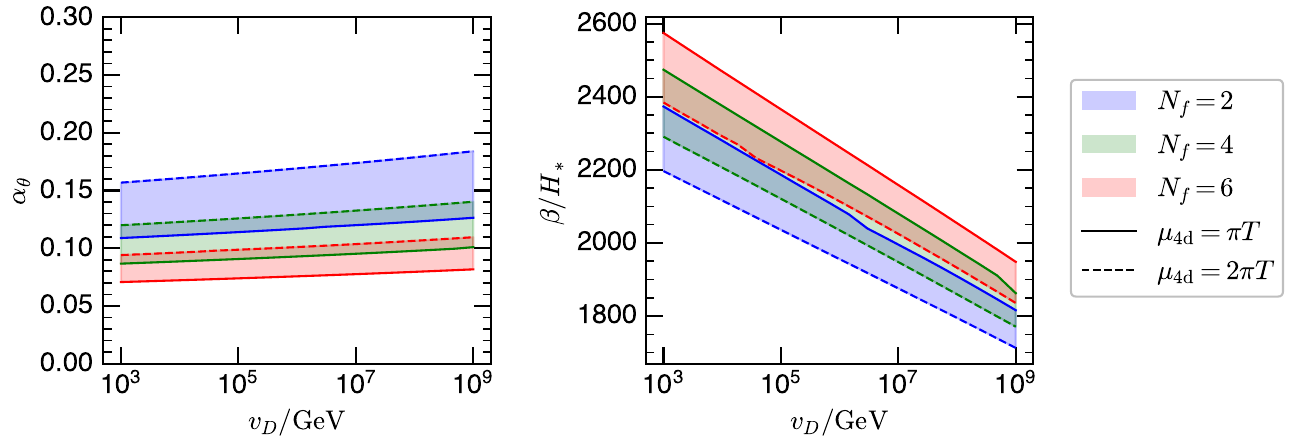}
    \caption{Dependence of the PT parameters $\alpha_\theta$ and
    $\beta/H_*$ on the symmetry-breaking scale $v_D$ for $g=0.769$,
    $\lambda=0.00669$, and different numbers of dark quarks.
    Solid and dashed lines denote the different choices of the hard matching scale, $\mu_{\text{4d}}=\pi T$ and $\mu_{\text{4d}}=2\pi T$, respectively.}
    \label{fig:SU4_vev_scan}
\end{figure}

This trend is also illustrated in \Figref{fig:SU4_vev_scan}, which shows
the $v_D$-dependence of $\alpha_\theta$ and $\beta/H_*$ for different
values of $N_f$ and the hard matching scale, while the couplings $g$ and
$\lambda$ are fixed at the values of BP C1 and C1$'$.  Although $N_f$
affects the RG running, the suppression of $\alpha_\theta$ at larger
$N_f$ is primarily due to the increased effective number of relativistic
degrees of freedom $g_*$.  
From the threshold function in \eqref{eq:K-threshold}, we expect
$T_n/v_D$ to decrease as $v_D$ increases, which in turn implies a larger
$\alpha_\theta$, since $\alpha_\theta$ is typically a decreasing
function of $T_n$. However, the observed enhancement of the PT strength
resulting from the variation in $v_D$ is relatively small.
The inverse duration $\beta/H_*$ increases if more dark quarks
are added and decreases as $v_D$ increases, the latter also being
expected from the $\beta$-dependence of the threshold function in
\eqref{eq:K-threshold}.  As before, we observe a significant dependence
of the PT parameters on the hard matching scale, illustrated here by the
bands between the solid and dashed lines.

\begin{figure}
    \centering
    \includegraphics[width=\linewidth]{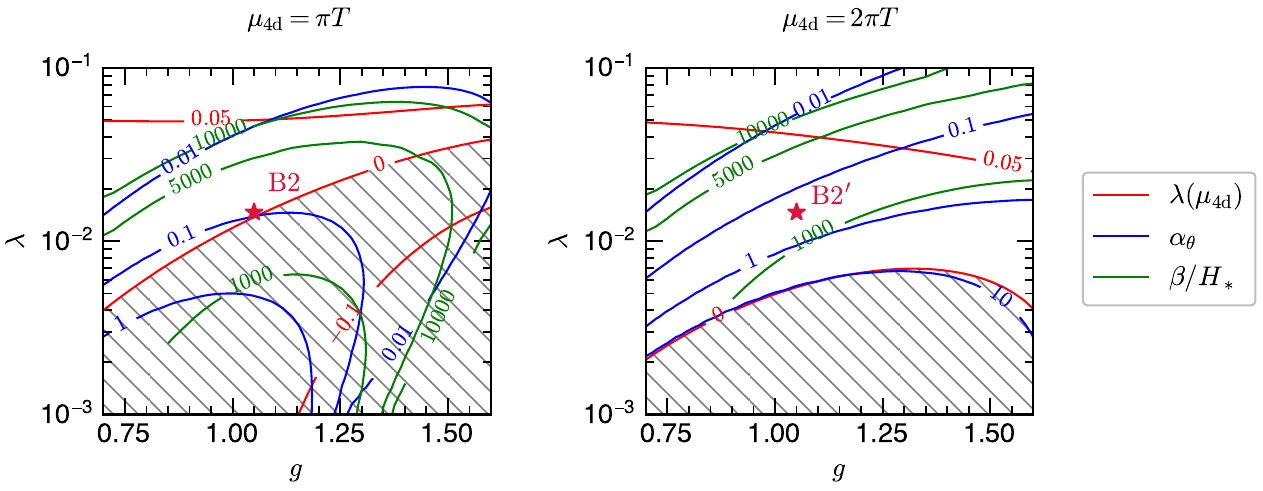}
    \caption{Quartic coupling at the hard matching scale
	and nucleation parameters as functions of the values of the
	couplings $g$ and $\lambda$ at the reference scale
	$\mu_\text{ref}=v_D=10^3\GeV$ for a dark sector with $SU(4)$ gauge
    symmetry and $1$ dark fermion.  The hard matching scale is set to
    $\mu_\text{4d}=\pi T$ in the left plot and to
	$\mu_\text{4d}=2 \pi T$ in the right one. The hatched areas are
    excluded due to negative values of $\lambda(\mu_\text{4d})$.
    }
    \label{fig:SU4_mu4d_BP}
\end{figure}

Finally, we drop the requirement of a fixed confinement scale
$\Lambda_\DYM$, allowing $g$ to vary freely in order to explore the dark
sector parameter space more extensively and to allow for a comparison with
the Abelian Higgs model.
In \Figref{fig:SU4_mu4d_BP}, we show contours for constant values of the
FOPT parameters $\alpha_\theta$ and $\beta/H_*$ as functions of the
couplings $g$ and $\lambda$, defined at the reference scale, which we
fix to $\mu_\text{ref}=v_D=10^3\GeV$.  We return to the case of one dark
fermion.  The red stars mark the positions of BP B2 and B2$'$.
The figure also includes contours for the value of
the quartic coupling at the hard matching scale.  That scale is set to
$\mu_\text{4d}=\pi T$ and $\mu_\text{4d}=2 \pi T$ in the left and right
plot, respectively.  For both choices, significant parts of the
parameter space (hatched areas) are excluded by the vacuum stability
requirement $\lambda(\mu_\text{4d})>0$.  In the allowed parameter space
regions, we generally observe stronger and faster FOPT than in the
$U(1)$ case, see \Figref{fig:U1_hard_scales_test}.

\begin{figure}
    \centering
    \hspace*{-1cm}
    \includegraphics[width=\linewidth]{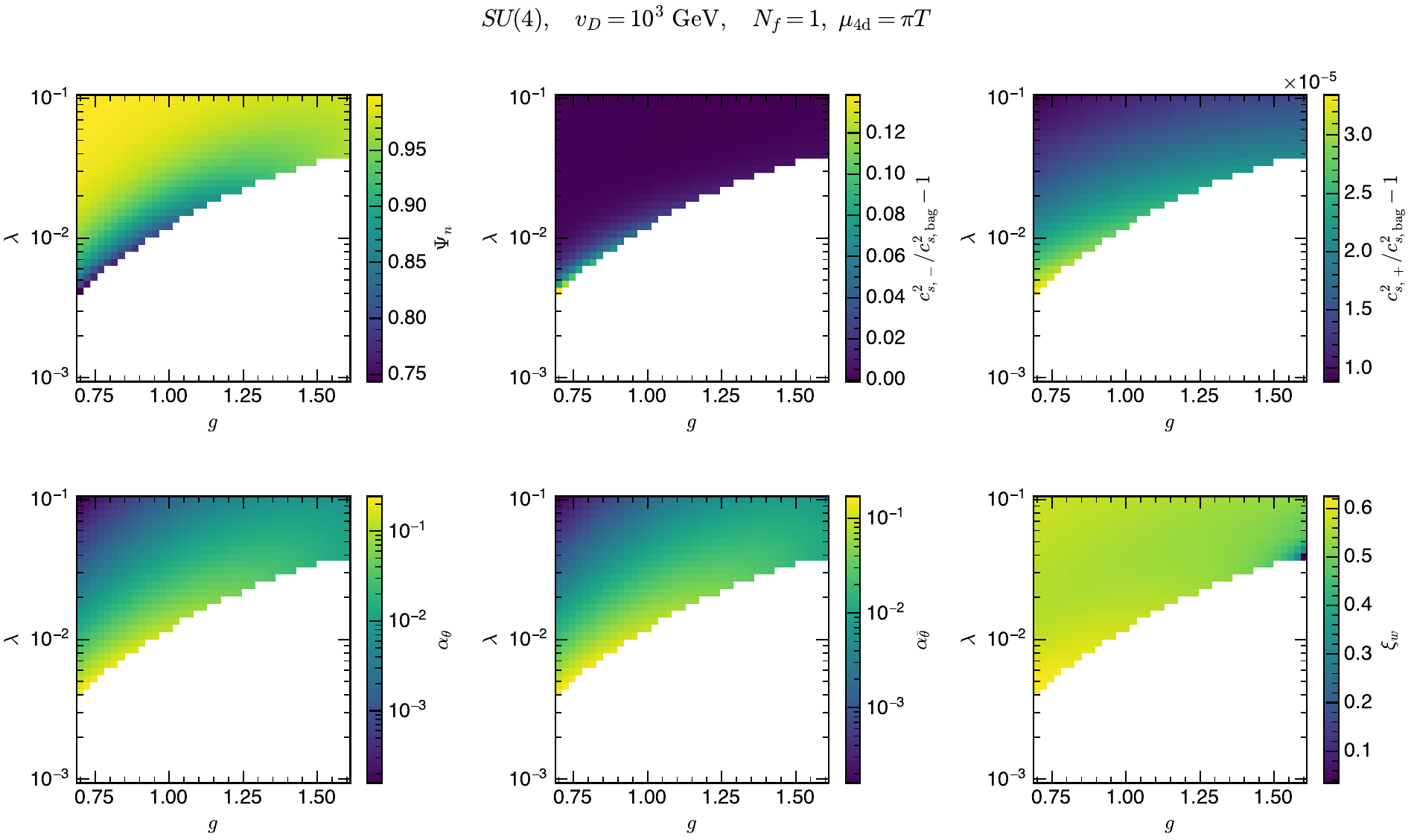}
    \caption{Density plots of the four input parameters for the LTE
    wall velocity computation $(\Psi_n,~c_{s,-}^2,~c_{s,+}^2,~\alpha_{\bar{\theta}})$,
    the phase transition strength $\alpha_{\theta}$, and the wall velocity $\xi_w$.
     The white region yields an unstable potential at the matching scale, i.e., $\lambda(\mu_{\text{4d}})<0$.}
    \label{fig:various_pars_su4}
\end{figure}

The different plots in \Figref{fig:various_pars_su4} allow to explore
the results for different thermodynamic parameters for the case
$v_D=10^3\GeV$ and $N_f=1$ in detail.
The enthalpy ratio $\Psi_n$ can differ significantly from $1$, which is
a marked difference to the $U(1)$ case where we find values larger than
$0.98$ in the entire parameter space.
The sound speed in both the broken and the symmetric phase is well
approximated by the value in the bag model, $c_{s,\text{bag}}^2=1/3$,
with the largest deviations occuring for small values of the couplings
close to the border of the region that is allowed by the vacuum stability
criterion.
There is no visible difference between the two strength parameters
$\alpha_\theta$ and $\alpha_{\bar\theta}$, although we can observe from
the values given in Tabs.~\ref{tab:SU4BP_Nf1} and~\ref{tab:SU4BP_v1e+6GeV}
that the differences are not negliglibe.
The wall velocity computed from these parameters (except $\alpha_\theta$)
in the LTE approximation remains close to $0.6$ in almost the entire
parameter space.

\subsection{Detection prospects} \label{sec:discussion}
As the last part of the discussion of our results, we consider the peak
GW amplitude obtained in both the $U(1)$ and the $SU(4)$ case, taking
the gauge coupling and quartic scalar coupling as free parameters while
fixing the symmetry-breaking scale at $v_D=10^3\GeV$, which results in a
peak frequency that is favorable for observations with LISA\@.
In order to quantify the detectability, we calculate the signal-to-noise
ratio (SNR) \cite{Allen:1997ad, Thrane:2013oya}
\be
\text{SNR}=\sqrt{\mathcal{T}\int_{f_{\text{min}}}^{f_{\text{max}}}df\,\left[\frac{h^2\Omega_{\text{GW}}(f)}{h^2\Omega_{\text{det}}(f)}\right]^2},
\ee
where
\be
h^2\Omega_{\text{GW}}(f)=\frac{2\pi^2}{3H_0^2}f^3 S_h(f)\quad,\quad h^2\Omega_{\text{det}}(f)=\frac{2\pi^2}{3H_0^2}f^3 S_n(f),
\ee
and $S_h(f)$, $S_n(f)$ are the strain and noise power spectral density
(PSD), respectively. We assume an observation time $\mathcal{T}=3$\,yr
and the noise PSD published in the LISA Science Requirements Document~\cite{LISADocument}.

\begin{figure}
    \centering
    \includegraphics[width=0.9\linewidth]{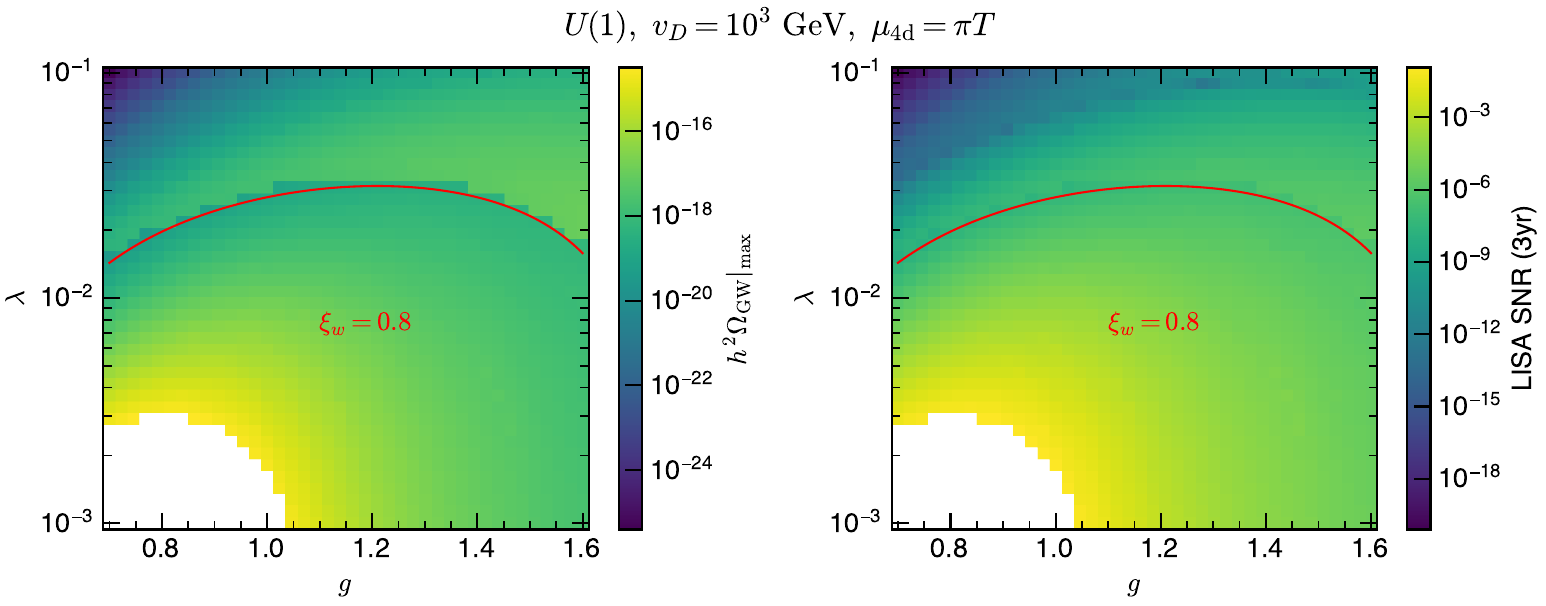}
    \par\vspace{0.3cm}
    \includegraphics[width=0.9\linewidth]{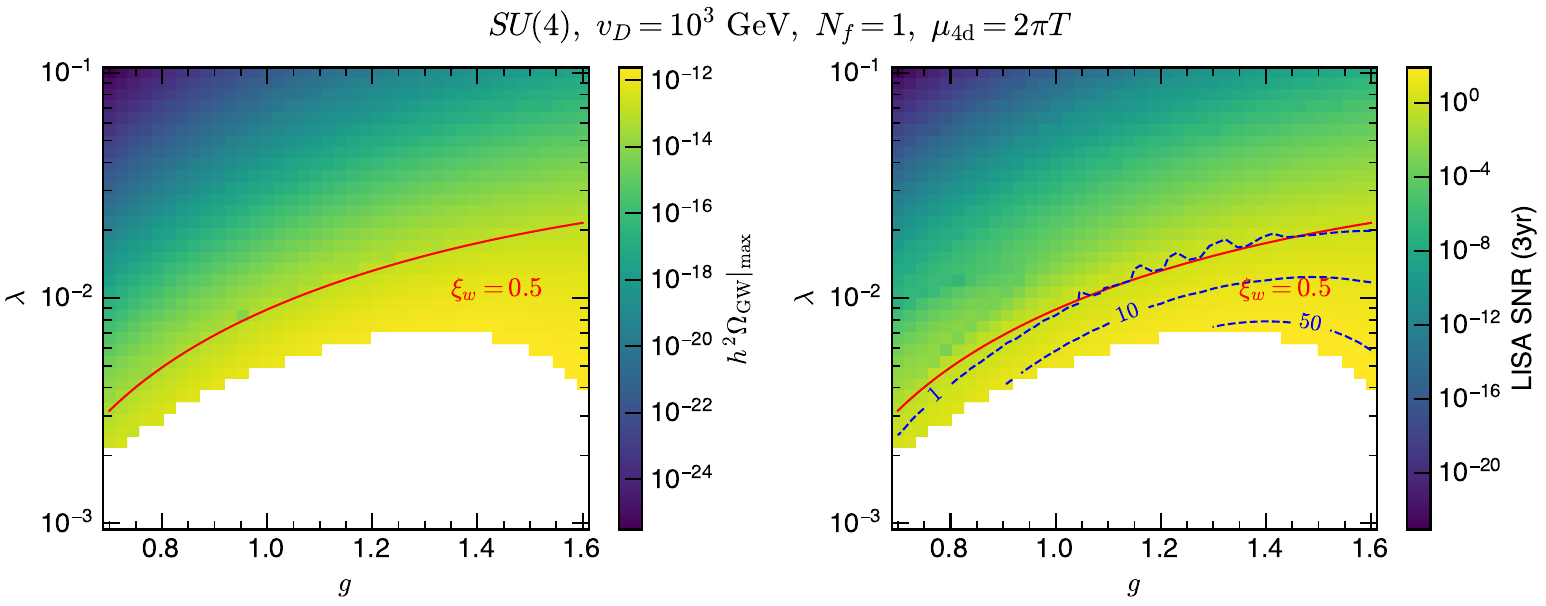}
    \caption{Density plots of the GW peak amplitude (left) and LISA 3-yr
    SNR (right) as functions of $g$ and $\lambda$. 
    Below the red curves, the wall velocity cannot be determined within the
    LTE framework, and we adopt conservative constant estimates.
    The dashed lines in the $SU(4)$ plot show contours of constant SNR.
    }
    \label{fig:lisa_detectability}
\end{figure}

As shown in \Figref{fig:SU4_Nf1_GW_experiments}, the $SU(4)$ BP B1--B5
lie below the power-law-integrated sensitivity curve of LISA\@. However,
choosing the matching scale to be $\mu_{\text{4d}}=2\pi T$ broadens the
allowed parameter space, allowing us to select values $(g,\lambda)$ that
yield detectable strain amplitudes, such as for BP B6$'$ and B7$'$.%
\footnote{Removing the dark fermions from the $SU(4)$ model would also
increase the signal strength but of course also remove the dark baryon
DM candidate.}
This is illustrated in \Figref{fig:lisa_detectability}, which shows the
density plots of the maximum GW amplitude,
$h^2\Omega_{\text{GW}}|_{\text{max}}$, and the LISA SNR for the $U(1)$
and $SU(4)$ models, respectively. The red curves indicate the boundaries
below which the wall velocity cannot be reliably determined within the
LTE framework. In the $U(1)$ case, this region is expected to the
runaway regime. In the $SU(4)$ case, the wall velocity cannot be
determined since the enthalpy density becomes negative. For these
regions, we assume uniform wall velocities as a conservative estimate,
$\xi_w=0.8$ for $U(1)$ and $\xi_w=0.5$ for $SU(4)$.

The signal generally appears stronger for $SU(4)$ than for $U(1)$ (note
the different color codings in the figure).  A strong signal requires a
small quartic coupling $\lambda \sim 10^{-3} \dots 10^{-2}$ in both
cases.  The dependence on the gauge coupling is less pronounced, with
the largest amplitudes found for smaller values for $U(1)$ and
moderately strong couplings $g\approx1.5$ for $SU(4)$.
The $SU(4)$ model allows SNR up to $\cO(10)$ and thus signals accessible
to LISA\@.  However, the viability of the corresponding parameter space
region is sensitive to the choice of matching scale, which implies a
sizable theoretical uncertainty in the calculated signal.  By contrast,
the SNR in the $U(1)$ model reaches only $\cO(10^{-1})$.

\section{Conclusions}

We have investigated first-order phase transitions in a dark sector that
is weakly coupled to the Standard Model. In particular, we have
considered spontaneous breaking of $U(1)$ and $SU(4)$ gauge symmetries.
For the non-Abelian symmetry, we have considered the breaking $SU(4)\to
SU(3)$ driven by a complex scalar transforming under the fundamental
representation.  We have also included fermions transforming under this
representation.  The fermion multiplets charged under the unbroken
subgroup $SU(3)$ form dark hadrons at the confinement scale $\Lambda_D$
of this subgroup, the lightest of which is a dark matter candidate.
Setting $\Lambda_D\sim1\GeV\sim 5\,\Lambda_{\text{QCD}}$ and assuming a
baryogeneis mechanism leading to baryon and dark baryon asymmetries of
the same order of magnitude then provides a possible explanation for the
observed ratio between baryonic and dark matter density.

We have employed dimensional reduction to construct a series of
3-dimensional effective field theories at finite-temperature.  This
framework allows to mitigate the theoretical uncertainties associated
with the conventional 4-dimensional approach, to which we compare using
the scenario with dark $U(1)$ symmetry and our earlier study
\cite{Kersten:2024ucm} as a reference.  Within this framework, Debye
screening effects are systematically incorporated into the effective
couplings, which we computed at next-to-leading order using
\texttt{DRalgo}~\cite{Schicho:2021cpc}.
A formal distinction from the 4d approach is worth emphasizing. In that
approach, the barrier in the effective potential is generated by the
thermal corrections. In contrast, within the 3d framework, the barrier
that first appears at the one-loop level is promoted to the tree-level
effective potential. The characteristic scale of the phase transition is
set by the thermal mass of the nucleating scalar field given in
\eq{eq:mnucl}. We identify this scale with the supersoft matching scale
of \eq{eq:supersoftScale}.
Based on the effective potential at the supersoft scale, we have
calculated the leading-order bounce action via \texttt{CosmoTransitions}
\cite{Wainwright:2011kj}, from which we obtained the nucleation rate as
well as the strength and duration of the first-order phase transition.
Besides, we have used the Local Thermal Equilibrium approximation in
order to determine the bubble wall velocity.

In the $SU(4)$ model, we have observed a strong sensitivity to the choice
of the hard matching scale, which indicates a significant theoretical
uncertainty due to neglected higher orders in perturbation theory.
Further sources of uncertainty are the breakdown of the scale hierarchy
at the bubble tail, which can cause the NLO contribution to the action
to play a role in the determination of the nucleation rate, and the
invalidity of the LTE approximation in parts of the parameter
space, where a rigorous computation of the wall velocity taking into
account out-of-equilibium friction is required.

As to the phenomenology of the gravitational-wave signal, we have
compared its strength in the $U(1)$ model with the one produced by the
breaking of the non-Abelian gauge symmetry.  We have found
that the phase transition strength and corresponding signal
amplitude is enhanced in the $SU(4)$ scenario.  However, only a small
part of the parameter space for a TeV-scale phase transition leads to
gravitational waves observable by LISA, and it is the part with the
largest uncertainties in the computation.  Gravitational waves from
phase transitions at scales up to $100\TeV$ might be accessible with
BBO.

Extending the Higgs or gauge sector (for example, using different scalar
representations such as the adjoint or a larger gauge group) can enhance
the gravitational-wave signal and potentially bring larger parts of the
parameter space within reach of LISA\@. Additional bosonic degrees of
freedom that acquire a field-dependent mass contribute to the thermal
cubic term, which raises the barrier between the minima.
The effect depends on the couplings as well as the number of states,
since the cubic term scales as the cube of the field-dependent mass. We
leave a quantitative study, including the thermal-mass screening of the
cubic term and the impact on bubble-wall dynamics, to future work.

\addtocontents{toc}{\protect\setcounter{tocdepth}{-1}}
\subsection*{Acknowledgments}

We thank Seong Chan Park and Yeji Park for their collaboration during different stages of this project.
We particularly thank Seong Chan Park for suggesting the
specific $SU(4)$ scenario we studied. We also thank Jorinde van de Vis and Philipp Schicho for useful discussions. 
The work of L.V.S.\ is supported by the National
Research Foundation of Korea (NRF) grant no.\ RS-2023-00273508.
J.K.\ was supported by the NRF's \emph{Brain Pool} program under grant
no.\ RS-2023-00283129, the Center for Quantum Spacetime (CQUeST) of
Sogang University funded by the NRF grant no.\ RS-2020-NR049598,
and the KIAS visitor program.

\appendix
\renewcommand{\thesubsection}{\thesection.\arabic{subsection}}
\renewcommand{\thesubsubsection}{\thesubsection.\arabic{subsubsection}}
\addtocontents{toc}{\protect\setcounter{tocdepth}{2}}

\section{Technical details about the extraction of phase transition parameters \label{app:technical_pfopt}}
\subsection{Hydrodynamic equations and energy budgets}
We introduce key quantities to describe hydrodynamic matching conditions to determine fluid velocity profiles and expansion modes. Relevant thermodynamic quantities are the pressure $p$, the energy density $e$, the enthalpy density $w$, and the entropy density $\sigma$, which are defined via
\bea
p(x^\mu,T)&=&-\mathcal{F}(x^\mu,T),\nn\\
e(x^\mu,T)&=&T\frac{\partial p(x^\mu,T)}{\partial T}-p(x^\mu,T),\nn\\
w(x^\mu,T)&=&e(x^\mu,T)+p(x^\mu,T)=T\frac{\partial p(x^\mu,T)}{\partial T},\nn\\
\sigma(x^\mu,T)&=&\frac{w(x^\mu,T)}{T},
\eea
where $\mathcal{F}$ is the free energy density, whose spacetime dependence is determined by the bubble profile $\phi(x^\mu)$. In principle, the temperature can have a non-trivial profile in spacetime, $T=T(x^\mu)$. For brevity, we omit the $(x^\mu,T)$ dependences hereafter unless necessary.

To simplify notation, we denote the zero-temperature effective potential by $V_0(\phi)\equiv V_{\text{4d}}(\phi,T=0)$ and the finite-temperature piece by $V_T(\phi)\equiv V_{\text{4d}}(\phi,T)-V_0(\phi)$. The energy-momentum tensor (EMT) of the scalar field can be expressed in terms of $V_0$,
\be
T_{\mu\nu}^\phi=\partial_\mu\phi\partial_\nu\phi-\eta_{\mu\nu}\left[\half\partial_\rho\phi\partial^\rho\phi-V_0(\phi)\right],
\ee
while the plasma EMT is
\be
T_{\mu\nu}^{\text{pl}}=\sum_i n_i\int\frac{d^3k}{(2\pi)^3 E_i}k_\mu k_\nu f_i(k,x),
\ee
where $f_i$ is the phase space distribution function for species $i$, and the sum runs over all plasma's degrees of freedom. In Local Thermal Equilibrium (LTE), this can be equivalently expressed in a perfect fluid form,\footnote{Note that the total enthalpy $w=w^{\text{pl}}$ and entropy $\sigma=\sigma^{\text{pl}}$ are solely the plasma contributions.}
\be
T_{\mu\nu}^{\text{pl}}=wu_\mu u_\nu-\eta_{\mu\nu}p^{\text{pl}},
\ee
where $u^\mu=(\gamma,\gamma\mathbf{v})$ is the plasma four-velocity, $\gamma=1/\sqrt{1-v^2}$ is the Lorentz factor, and $p^{\text{pl}}=-V_T(\phi)$ is a purely plasma contribution to the pressure. For a constant $\phi$ background, the total pressure can be identified as minus the effective potential including finite temperature contributions:
\be
p=-\mathcal{F}=-V_{\text{4d}}(\phi,T).
\ee
We denote quantities evaluated just outside and inside the wall by the subscripts $+$ and $-$, respectively. More generally, quantities in the symmetric and broken phases are labeled with subscripts $s$ and $b$, respectively. Furthermore, we define the notation \cite{Giese:2020rtr,Giese:2020znk}
\bea
\label{eq:DeltaX}
\Delta X\equiv X_+-X_-&=&X_s(T_+)-X_b(T_-)\nn\\
&=&\underbrace{X_s(T_+)-X_b(T_+)}_{\equiv DX(T_+)}+\underbrace{X_b(T_+)-X_b(T_-)}_{\equiv\delta X}
\eea
for any thermodynamic quantity $X$.

The continuity equation
\be
\label{eq:contiEq}\partial^\mu T_{\mu\nu}=\partial^\mu T^\phi_{\mu\nu}+\partial^\mu T^{\text{pl}}_{\mu\nu}=0
\ee
reduces to the matching equations
\bea
\label{eq:matchingEq1}\Delta(wv^2\gamma^2+p)&=& (w_+ v_+^2\gamma_+^2+p_+)-(w_- v_-^2\gamma_-^2+p_-)=0,\\
\label{eq:matchingEq2}\Delta(wv\gamma^2)&=&w_+ v_+ \gamma_+^2-w_- v_- \gamma_-^2=0,
\eea
from which one finds
\be
\label{eq:vpmMatching}v_+ v_-=\frac{p_+ -p_-}{e_+ -e_-},\quad\frac{v_+}{v_-}=\frac{e_-+p_+}{e_++p_-}.
\ee
The sound speeds in each phase are given by
\be
c_{s,s/b}^2(T)\equiv\pdv{p_{s/b}}{e_{s/b}}=\frac{\partial p_{s/b}/\partial T}{T\partial^2 p_{s/b}/\partial T^2}.
\ee
We assume a uniform sound speed in each phase and assume $T_+\approx T_-\approx T_n$, which is valid when the phase transition is not too strong. With this approximation, the sound speeds are given by
\be
c_{s,\pm}^2\approx c_{s,s/b}^2(T_n)=\left.\frac{\partial p_{s/b}/\partial T}{T\partial^2 p_{s/b}/\partial T^2}\right|_{T_n}.
\ee
A general EoS can be parametrized by
\be
p_\pm=\frac{1}{3}a_\pm T_\pm^4-\epsilon_\pm,\quad e_\pm=a_\pm T_\pm^4+\epsilon_\pm,
\ee
where
\be
a_\pm\equiv\frac{3}{4T_\pm^3}\left.\pdv{p}{T}\right|_\pm=\frac{3w_\pm}{4T_\pm^4},\quad\epsilon_\pm\equiv\frac{1}{4}(e_\pm-3p_\pm).
\ee
In the relativistic gas approximation---commonly referred to as the bag EoS---all particle species in the plasma are treated as radiation. In the bag model, $\epsilon_+=\epsilon$ is known as the bag constant, while $\epsilon_-=0$, and the sound speed is given by the conformal value, $c_{s,\text{bag}}^2=1/3$.

Introducing the quantity
\be
\label{eq:alpha_epsilon_plus}\alpha_{\epsilon+}\equiv\frac{\epsilon}{a_+ T_+^4}=\frac{4\epsilon}{3w_+},
\ee
the matching conditions \eq{eq:vpmMatching} lead to
\be
v_+=\frac{1}{1+\alpha_\epsilon}\left[\parent{\frac{v_-}{2}+\frac{1}{6v_-}}\pm\sqrt{\parent{\frac{v_-}{2}+\frac{1}{6v_-}}^2+\alpha_\epsilon^2+\frac{2}{3}\alpha_\epsilon-\frac{1}{3}}\right].
\ee
Two branches of solutions corresponding to the signs $\pm$ describe detonation ($v_+>v_-$) and deflagration modes ($v_+<v_-$), respectively. It was argued in \cite{Ai:2023see} that detonation solutions are not physical within the LTE approximation; therefore, we do not consider this class of solutions.

\eq{eq:alpha_epsilon_plus} is commonly known as the strength of the phase transition. Using the bag model identity $\frac{3}{4}w=\rho_{R}$, \eq{eq:alpha_epsilon_plus} reduces to the ratio of vacuum energy density to the radiation energy density,
\be
\alpha_{\epsilon+}=\frac{\epsilon}{\rho_{R,+}}=\frac{\epsilon}{e_+ -\epsilon}.
\ee
We introduce the trace anomaly divided by 4,
\be
\theta\equiv\frac{1}{4}\eta^{\mu\nu}T^{\text{pl}}_{\mu\nu}=\frac{1}{4}(e-3p),
\ee
which motivates another definition of $\alpha$,\footnote{Several different definitions of $\alpha$ are used in the literature \cite{Giese:2020znk}.}
\be
\label{eq:alpha_theta}\alpha_\theta\equiv\frac{4D\theta(T_n)}{3w_n}=\frac{4(\theta_s(T_n)-\theta_b(T_n))}{3w_s(T_n)}.
\ee
Note that we have dropped a subscript $n$ for the quantities which are evaluated at the nucleation temperature. It is then straightforward to find
\be
\label{eq:alpha_theta2}\alpha_\theta=\frac{1}{\rho_{R,n}}\left[DV_{\text{4d}}(T_n)-\frac{T_n}{4}D\parent{\pdv{V_{\text{4d}}}{T}}(T_n)\right],
\ee
where we have used $DX(T)\equiv X_s(T)-X_b(T)$ defined in \eqref{eq:DeltaX}.

While \eq{eq:alpha_theta2} is the most commonly used definition in the phase transition literature, it is often generalized to accommodate model-independent matching equations,
\be
\label{eq:alpha_theta_bar}
\alpha_{\bar{\theta}}\equiv\frac{4D\bar{\theta}(T_n)}{3w_n},
\ee
where we have introduced the pseudotrace
\be
\bar{\theta}\equiv\frac{1}{4}\parent{e-\frac{p}{c_s^2}}
\ee
to account for deviations in the sound speed from its value in the bag model. Note that in the bag model, $\alpha_\epsilon=\alpha_\theta=\alpha_{\bar{\theta}}$.

\subsection{Fluid profiles and wall velocity determination in LTE \label{eq:details_wall_velocity}}
For a spherically symmetric bubble wall, the absence of an intrinsic length scale implies an infinite family of self-similar solutions, each depending solely on the dimensionless variable $\xi\equiv R/t$, where $R$ denotes the distance from the bubble center, and $t$ is the time elapsed since bubble nucleation. It is convenient to describe the velocity profile in the bubble rest frame, or cosmic frame,
\be
u^\mu_{\cf}=\gamma_{\text{cf}}(1,\vcf,0,0),\quad\bar{u}^\mu_{\cf}=\gamma_{\text{cf}}(\vcf,1,0,0),
\ee
where we have used the spherical coordinates for the spatial part. Then the continuity equation \eqref{eq:contiEq} reduces to ODEs for the fluid profile $\vcf(\xi)$ and the temperature profile \cite{Laurent:2022jrs}:
\bea
2\frac{\vcf}{\xi}&=&\gamma_{\cf}^2(1-\vcf\xi)\parent{\frac{\mathfrak{v}^2(\xi,\vcf)}{c_s^2}-1}\partial_\xi\vcf,\\
\label{eq:Tprofile}\partial_\xi T&=&T\gamma_{\text{cf}}^2\mathfrak{v}(\xi,\vcf)\partial_\xi\vcf,
\eea
where $\mathfrak{v}(\xi,v)\equiv\frac{\xi-v}{1-\xi v}$ is the Lorentz-boosted fluid velocity. The plasma temperature in the symmetric phase, $T_+$, coincides with the nucleation temperature $T_n$ for a detonation solution. In contrast, for deflagration/hybrid solutions, the temperature at the wall front, $T_+$, can be determined by solving \eqref{eq:Tprofile} from the shock front, $T_{\text{sh},+}=T_n$. Altogether, this leads to two equations Eqs.~\eqref{eq:matchingEq1}-\eqref{eq:matchingEq2} with three unknowns $v_+,~v_-,~T_-$. The degeneracy can be resolved by fixing the wall velocity $\xi_w$, which, in principle, should be determined independently. However, it was pointed out that a third matching condition can be derived from the continuity equation \eqref{eq:contiEq} together with the scalar field equation of motion in LTE, which is equivalent to entropy conservation \cite{Ai:2021kak}. In the wall frame, the matching condition reads
\be
\Delta(\sigma\gamma v)=\sigma_+\gamma_+ v_+-\sigma_-\gamma_- v_-=0,
\ee
which, using \eqref{eq:matchingEq2}, can be rewritten as
\be
\gamma_+ T_+=\gamma_- T_-.
\ee
Together with \eqref{eq:matchingEq1} and \eqref{eq:matchingEq2}, this provides a simple, model-independent way to determine the wall velocity \cite{Ai:2023see}. It turns out that the wall velocity is determined by four parameters: $\alpha_{\bar{\theta}},\,c_{s,+}^2,\,c_{s,-}^2$, and the ratio of enthalpies $\Psi_n\equiv\Psi(T_n)$:
\be
\Psi(T)\equiv\frac{w_b(T)}{w_s(T)}.
\ee
For the benchmark points in Tabs.~\ref{tab:U1BP} and~\ref{tab:SU4BP_Nf1} we compute $\xi_w$ in the local thermal equilibrium (LTE) approximation~\cite{Ai:2021kak,Ai:2023see}. Strictly, LTE requires the mean free path of the dark-sector particles to be much shorter than the wall width~\cite{Krajewski:2024xuz}. For $g\simeq0.75$--$1.3$, i.e.\ $\alpha_{\rm D}=g^2/4\pi\simeq 0.04$--$0.13$, the relevant scattering rates scale as $\alpha_{\rm D}^2T$~\cite{Arnold:2000dr}, so this is not guaranteed. Since out-of-equilibrium effects only add friction, the quoted $\xi_w$ should be read as upper bounds~\cite{Ai:2024btx}; in the singlet extension of the SM, out-of-equilibrium corrections were found to be mostly subdominant~\cite{Laurent:2022jrs},
but this remains to be checked for the present models. For A2--A5 the LTE solution runs away ($\xi_w\approx1$), where LTE itself breaks down~\cite{Ai:2023see}, and for the points with $\alpha\gtrsim1$ no LTE solution was found.

\subsection{Efficiency factor} \label{app:Efficiency}
The total energy density can be written as
\be
T_{00}=w\gamma_{\text{cf}}^2 \vcf^2+\half(\dot{\phi}^2+(\nabla\phi)^2)+\frac{3}{4}w+\theta,
\ee
which allows the identification of the fluid kinetic energy density:
\be
\rho_{\text{fl}}=T_{00}(\vcf)-T_{00}(0)=w\gamma_{\text{cf}}^2 \vcf^2.
\ee
The average kinetic energy density of the single bubble is the total kinetic energy divided by the bubble volume:
\be
\label{eq:rhofl}
\bar{\rho}_{\text{fl}}=\frac{4\pi}{\frac{4\pi}{3}R_w^3}\int_0^\infty dR\,R^2 w\gamma_{\text{cf}}^2 \vcf^2=\frac{3}{\xi_w^3}\int_0^1 d\xi\,\xi^2 w\gamma_{\text{cf}}^2 \vcf^2.
\ee
We define the kinetic energy fraction
\be
\label{eq:kin-fraction}
K\equiv\frac{\bar{\rho}_{\text{fl}}}{e_n},
\ee
where $e_n=e_b(T_n)$, and the efficiency factor
\be
\label{eq:eff-factor}
\kappa\equiv\frac{4\bar{\rho}_{\text{fl}}}{3\alpha_{\bar{\theta}}w_n}.
\ee
Our quantity of interest is $K$, which ultimately determines the overall amplitude of the GWs. This can be obtained either by directly integrating \eqref{eq:rhofl} over the fluid profile or by calculating the efficiency factor in a model-independent way.

\begin{figure}[t]
    \centering
    \includegraphics[width=1\linewidth]{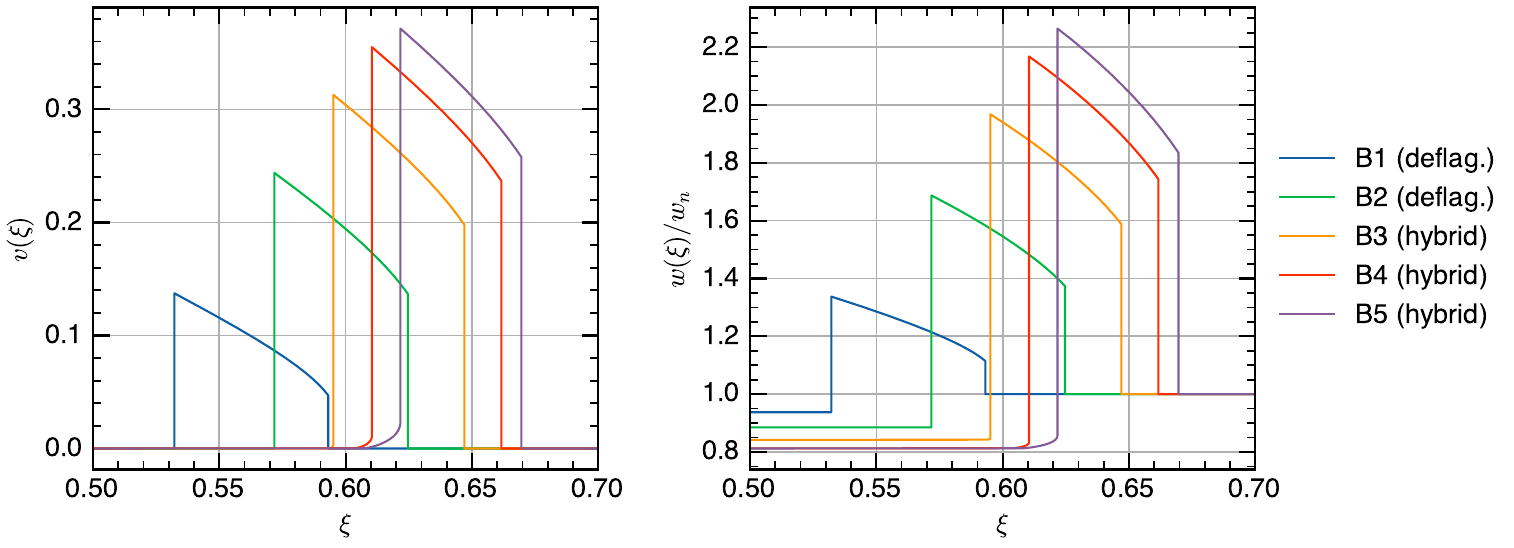}
    \caption{Fluid profiles (left) and enthalpy ratios (right) for benchmark points B1--B5.}
    \label{fig:fluidProfileB1-5}
\end{figure}
As an example, we present the fluid profiles and enthalpy ratios for our
benchmark points B1--B5 in \Figref{fig:fluidProfileB1-5}. The expansion
mode of B1--B2 is of the deflagration type, in which the wall velocity
is smaller than the sound speed $c_{s,-}$, whereas B3--B5 correspond to the hybrid type, characterized by a rarefaction wave behind the wall.

For our analysis, we extracted the efficiency factor \eqref{eq:eff-factor} in the bag model, which reduces to
\be
\kappa=\frac{\bar{\rho}_{\text{fl}}}{\rho_{R,n}\alpha_{\bar{\theta}}}=\frac{\bar{\rho}_{\text{fl}}}{\rho_{R,n}\alpha_{\text{bag}}}=\frac{\bar{\rho}_{\text{fl}}}{\epsilon},
\ee
where we have identified
$\alpha_{\text{bag}}\equiv\alpha_\epsilon=\alpha_\theta=\alpha_{\bar{\theta}}$.
We use the numerical fits of $\kappa$ given in \cite{Espinosa:2010hh},
which is a function of $\xi_w$, $\alpha_{\text{bag}}$, and the expansion
mode (deflagration or hybrid). Then one finds
\be
\label{eq:kin-fraction-bag}
K=\frac{3\alpha_{\text{bag}}w_n}{4e_n}\kappa(\alpha_{\text{bag}},\xi_w)|_{\text{bag}}=\frac{\kappa\alpha_{\text{bag}}}{1+\alpha_{\text{bag}}}.
\ee

\subsection{Runaway criterion} \label{app:Runaway}
The GW contribution from bubble wall collisions is expected to be
relevant only for \emph{runaway} bubble walls, where a significant
fraction of the released vacuum energy remains stored in the scalar
field rather than being transferred to the surrounding plasma. In this
case, the bubble wall continues to accelerate after nucleation, and the
resulting gravitational-wave spectrum can be described by the envelope
approximation~\cite{Kosowsky:1992rz,Huber:2008hg,Weir:2016tov}. For
non-runaway thermal phase transitions, however, plasma interactions
rapidly bring the wall to a terminal velocity, the scalar field
contribution is strongly suppressed ($\kappa_\phi\simeq0$), and the
dominant GW source is instead the long-lived acoustic period, with a subdominant contribution from magnetohydrodynamic turbulence~\cite{Hindmarsh:2015qta,Caprini:2019egz}. Following the prescription of Ref.~\cite{Espinosa:2010hh}, runaway solutions occur when the transition strength satisfies $\alpha>\alpha_\infty$, where $\alpha_\infty$ is the critical value above which the driving force exceeds the maximum friction exerted by the plasma. In this regime, the scalar field efficiency factor is given by $\kappa_\phi=1-\alpha_\infty/\alpha$, with
\begin{align}
\label{eq:alpha_inf}
\alpha_\infty
=
\frac{5}{4\pi^2 g_* T_n^2}
\sum_i c_i\,\Delta m_i^2.
\end{align}
Here, \(g_*\) denotes the effective number of relativistic degrees of freedom, \(T_n\) is the nucleation temperature, and $\Delta m^2_i$ represents the change in the squared mass of the species $i$ across the bubble wall, defined as 
\begin{align}
\Delta m_i^2 = m_i^2(\phi_-)-m_i^2(\phi_+).
\end{align}
The coefficients \(c_i\) are given by
\begin{align}
c_i=
\begin{cases}
n_i, & \text{for bosons},\\[2mm]
n_i/2, & \text{for fermions},
\end{cases}
\end{align}
where \(n_i\) denotes the number of internal degrees of freedom of particle species \(i\).
The only relevant contributions come from the gauge bosons (vector and temporal). Since the temporal scalars give negligible contributions ($\sim g^{5/2} T$) compared to the vector bosons ($g^{3/2}T$), we retain only the vector boson contributions. The relevant mass eigenvalues are $M_{V1}^2$ and $M_{V2}^2$, as given in \eq{eq:SU4MassEigenvalue}. The corresponding coefficients are $c_{V1}=6\times 3=18$ and $c_{V2}=1\times 3=3$.

\bibliographystyle{JHEP}
\bibliography{ref}
\end{document}